\documentclass{article}
\usepackage{iclr2027_conference,times}
\usepackage{hyperref}
\usepackage{url}
\usepackage{amsmath,amssymb,amsthm,mathtools}
\usepackage{booktabs}
\usepackage{multirow}
\usepackage{graphicx}
\usepackage{xcolor}
\usepackage{colortbl}
\usepackage{array}
\usepackage{tabularx}
\usepackage{subcaption}
\usepackage{microtype}
\usepackage{float}

\newtheoremstyle{enbpstyle}
  {5pt}
  {5pt}
  {\normalfont}
  {}
  {\bfseries}
  {.}
  {0.5em}
  {\textbf{\thmname{#1}\thmnumber{ #2}\thmnote{ (#3)}}}

\theoremstyle{enbpstyle}
\newtheorem{enbpproposition}{Proposition}

\newcommand{\Vset}{\mathcal V}
\newcommand{\Cset}{\mathcal C}
\newcommand{\Eset}{\mathcal E}
\newcommand{\Nbh}{\mathcal N}
\newcommand{\BE}{\mathbf B_{\mathrm E}}
\newcommand{\BS}{\mathbf B_{\mathrm S}}
\newcommand{\yes}{\checkmark}

\title{Embedded Neural Belief Propagation: More Dimensions, Better Beliefs}

\author{%
{\normalfont
\begin{tabular}[t]{@{}l@{\hspace{2em}}l@{}}
\begin{tabular}[t]{@{}l@{}}\textbf{HyeongUk Kwon}\\ University of Ulsan\\ \texttt{ghk9927@gmail.com}\end{tabular}
&
\begin{tabular}[t]{@{}l@{}}\textbf{Ju-Hyeong Lee}\\ University of Ulsan\\ \texttt{xkca2446@gmail.com}\end{tabular} \\ \noalign{\vskip 1.1em}
\begin{tabular}[t]{@{}l@{}}\textbf{Sang-Hyo Kim}\\ Sungkyunkwan University\\ \texttt{iamshkim@skku.edu}\end{tabular}
&
\begin{tabular}[t]{@{}l@{}}\textbf{Yongjune Kim}\\ Pohang University of Science and Technology (POSTECH)\\ \texttt{yongjune@postech.ac.kr}\end{tabular} \\ \noalign{\vskip 1.1em}
\begin{tabular}[t]{@{}l@{}}\textbf{Dae-Young Yun}\\ University of Ulsan\\ \texttt{yundy@mail.ulsan.ac.kr}\end{tabular}
&
\begin{tabular}[t]{@{}l@{}}\textbf{Hee-Youl Kwak}\\ University of Ulsan\\ \texttt{ghy1228@gmail.com}\end{tabular}
\end{tabular}}%
}

\iclrfinalcopy
\newcommand{\arxivheader}{Preprint}

\begin{document}
\raggedbottom
\maketitle
\lhead{\arxivheader}

\begin{abstract}
Recently, Transformer-based decoders have achieved state-of-the-art performance on short codes, surpassing conventional belief propagation (BP) decoders. However, processing high-dimensional representations through attention incurs substantial computational cost. In this paper, we propose Embedded Neural Belief Propagation (E-NBP), which combines the efficiency of BP with the expressive power of high-dimensional representations. E-NBP embeds channel information into \(d\)-dimensional vectors and propagates message vectors along Tanner-graph edges. A key design choice is to perform intra-dimensional check-node updates to maintain low complexity, while performing cross-dimensional variable-node updates to improve decoding performance. On CCSDS$(128,64)$ at $E_b/N_0=6$ dB, E-NBP reduces BER by 98.1\% relative to CrossMPT while requiring 73.7\% fewer FLOPs than EfficientMPT. These findings show that vector messages enable BP to compete with Transformer-based decoders while retaining its computational efficiency.
\end{abstract}

\section{Introduction}
\label{sec:introduction}

Error-correcting codes (ECCs) enable reliable communication over noisy channels by introducing structured redundancy that allows receivers to decode transmitted information. Belief propagation (BP) is a widely used iterative decoding algorithm, offering strong error-correction performance at low computational cost \citep{richardson2001capacity}. BP exchanges scalar messages along the edges of a Tanner graph and is particularly effective for long and sparse codes. For short or dense codes, however, Tanner graphs often contain many short cycles, causing repeated messages to become correlated and thereby limiting BP's decoding performance \citep{richardson2001capacity,nachmani2018deep}.

Neural belief propagation (NBP) decoders address this limitation by introducing learnable weights into BP updates to mitigate the effects of short cycles \citep{nachmani2016learning,nachmani2018deep}. Subsequent studies have further improved NBP through advances in parameterization, conditioning, compression, and training strategies \citep{nachmani2019hyp,nachmani2021autoregressive,buchberger2021pruning,kwak2025boosted}. Graph neural network (GNN)-based decoders use high-dimensional node representations and learned message updates to improve decoding performance \citep{cammerer2022gnn}. Despite these advances, BP-based iterative decoding has yet to achieve universally strong performance across diverse code families.

Transformer-based decoders, including ECCT, CrossMPT, and EfficientMPT, have opened a promising direction for addressing these limitations by combining high-dimensional embeddings with attention mechanisms \citep{choukroun2022ecct,park2025crossmpt,park2026efficientmpt}. On short- and moderate-length code benchmarks, these decoders outperform conventional BP-based decoders. High-dimensional representations play an important role in these performance gains, providing greater expressive capacity than scalar BP messages. However, processing these representations through attention incurs substantial computational and memory costs, limiting their practical applicability.

Motivated by these developments, we augment NBP with high-dimensional representations to surpass the performance of transformer-based decoders while retaining efficient Tanner-graph-based iterative decoding. We propose \emph{Embedded Neural Belief Propagation} (E-NBP), which embeds each channel log-likelihood ratio (LLR) into a $d$-dimensional vector and propagates vector messages along Tanner-graph edges. This extension increases the expressive capacity of BP messages beyond scalar representations. In the variable-to-check (V2C) update, E-NBP separately transforms the extrinsic message aggregate and self-edge feedback, enabling cross-dimensional information exchange to improve decoding performance. In the check-to-variable (C2V) update, E-NBP applies the conventional sum-product (SP) operation independently in each dimension to maintain low computational complexity. Together, these updates enable high-dimensional message processing while preserving the iterative BP update structure.

Extensive experiments across BCH, polar, and LDPC codes demonstrate the effectiveness and efficiency of E-NBP. On CCSDS$(128,64)$ at $E_b/N_0=6$ dB, E-NBP achieves a 98.1\% lower BER than CrossMPT, the best-performing Transformer baseline on this code, while reducing FLOPs by 73.7\% relative to EfficientMPT, the most computationally efficient Transformer baseline. 
On BCH$(63,45)$, E-NBP with 12 iterations outperforms scalar BP even with up to 800 decoding iterations. These results suggest that increasing the message dimension can improve decoding performance more effectively than further increasing the iteration count.
Together, these results show that augmenting BP with high-dimensional representations can outperform strong Transformer-based decoders and exceed the performance plateau of scalar BP even as the number of iterations increases.

\paragraph{Main contributions.}
Our contributions are summarized as follows.
\begin{itemize}
    \item \textbf{Vector-message extension of NBP.}
    We propose E-NBP, which extends scalar BP messages to $d$-dimensional vectors through learnable LLR embeddings, bringing high-dimensional representations to Tanner-graph-based iterative decoding.

    \item \textbf{Cross-dimensional information exchange.}
    We enable cross-dimensional information exchange through separate transformations of the extrinsic message aggregate and self-edge feedback in V2C updates, while retaining intra-dimensional independent SP operations in C2V updates.

    \item \textbf{Toward universal BP-based decoding.}
    Without attention or general neural message transformations, E-NBP retains conventional BP-style sum and product operations while achieving strong performance across BCH, polar, and LDPC codes with diverse graph structures, demonstrating the broad applicability of high-dimensional BP decoding.

\end{itemize}

\section{Related Work}
\label{sec:related_work}

We categorize existing neural decoders into \emph{BP-based decoders} and \emph{Transformer-based decoders}.
Table~\ref{tab:decoder_structure} summarizes their message representations and update operations, together with those of E-NBP for comparison.

\subsection{BP-Based Decoders}

BP decoders iteratively update decoding messages using SP operations, providing low computational complexity and a hardware-friendly decoding structure \citep{richardson2001capacity}. For short or dense codes, however, short cycles induce correlations among exchanged messages and can limit decoding performance. NBP mitigates this limitation by introducing learnable weights into BP message updates \citep{nachmani2016learning,nachmani2018deep}. Subsequent studies have further improved NBP through alternative parameterizations, hypernetworks, autoregressive conditioning, pruning, and improved training strategies \citep{nachmani2019hyp,nachmani2021autoregressive,buchberger2021pruning,kwak2025boosted}. Despite these advances, the underlying BP messages remain scalar, limiting their expressive capacity.

Neural enhanced BP combines BP with a factor-graph GNN that learns to improve BP messages \citep{satorras2021nebp}, while \citet{cammerer2022gnn} proposed a GNN decoder that employs high-dimensional node representations and vector messages with MLP-based message updates. E-NBP also employs vector messages, but differs in retaining the underlying BP update structure on the Tanner graph. In particular, E-NBP retains the conventional BP message-update operations while extending the messages themselves to high-dimensional representations, avoiding general neural transformations in the update rules. This preserves the hardware-friendly structure of BP while increasing its message expressiveness, enabling strong decoding performance across both sparse and dense code structures.

\subsection{Transformer-Based Decoders}
Transformer-based decoders embed channel magnitudes and syndromes into tokens and process them through attention mechanisms.
ECCT uses self-attention to exchange information among these tokens \citep{choukroun2022ecct}. CrossMPT separates magnitude and syndrome representations into two streams and exchanges information through cross-attention, achieving strong decoding performance across various code classes \citep{park2025crossmpt}. EfficientMPT, a recent efficiency-oriented Transformer decoder, introduces EEC attention to reduce the computational cost of Transformer-based decoding and extend it to longer codes \citep{park2026efficientmpt}. Despite these advances, processing high-dimensional token representations remains computationally expensive. In contrast, E-NBP avoids attention-based token processing and retains BP-based Tanner-graph message passing, aiming to combine expressive vector messages with efficient decoding operations.

\begin{table*}[t]
    \centering
    \caption{Architectural comparison by decoder category, message representation, and update operation.}
    \label{tab:decoder_structure}
    \footnotesize
    \setlength{\tabcolsep}{3pt}
    \renewcommand{\arraystretch}{0.8}
    \renewcommand{\tabularxcolumn}[1]{m{#1}}

    \begin{tabularx}{\textwidth}{
        @{}
        >{\centering\arraybackslash}m{1.7cm}
        >{\centering\arraybackslash}m{4.0cm}
        >{\centering\arraybackslash}m{3.4cm}
        >{\centering\arraybackslash}X
        @{}
    }
        Category & Decoder & Message representation & Update operation \\
        \midrule

        \multirow[c]{4}{1.7cm}{\centering BP}
        & BP {\scriptsize\citep{richardson2001capacity}}
        & \multirow[c]{2}{3.4cm}{\centering Scalar edge messages}
        & BP \\
        \cmidrule(lr){2-2}\cmidrule(lr){4-4}

        & NBP {\scriptsize\citep{nachmani2016learning,nachmani2018deep}}
        & & Weighted BP \\
        \cmidrule(lr){2-4}

        & GNN {\scriptsize\citep{cammerer2022gnn}}
        & \multirow[c]{2}{3.4cm}{\centering Vector edge messages}
        & MLP-based \\
        \cmidrule(lr){2-2}\cmidrule(lr){4-4}

        & \textbf{E-NBP (ours)}
        & & \textbf{Weighted BP + cross-dimensional exchange} \\

        \midrule

        \multirow[c]{3}{1.7cm}{\centering Transformer}
        & ECCT {\scriptsize\citep{choukroun2022ecct}}
        & \multirow[c]{3}{3.4cm}{\centering Embedded tokens}
        & Masked self-attention \\
        \cmidrule(lr){2-2}\cmidrule(lr){4-4}

        & CrossMPT {\scriptsize\citep{park2025crossmpt}}
        & & Masked cross-attention \\
        \cmidrule(lr){2-2}\cmidrule(lr){4-4}

        & EfficientMPT {\scriptsize\citep{park2026efficientmpt}}
        & & EEC attention \\

        \bottomrule
    \end{tabularx}
\end{table*}

\section{Background}
\label{sec:background}

\subsection{Channel Coding Preliminaries}

Consider a binary linear block code of length $n$, dimension $k$, and rate $R=k/n$. A binary codeword $\mathbf{x}=[x_1,\ldots,x_n]^{\mathsf T}$ satisfies $\mathbf{H}\mathbf{x}=\mathbf{0}\pmod 2$, where $\mathbf{H}\in\{0,1\}^{m\times n}$ is a parity-check matrix. Binary phase-shift keying (BPSK) maps $x_v$ to $b_v=(-1)^{x_v}$, and transmission over an AWGN channel gives $y_v=b_v+\nu_v$ with $\nu_v\sim\mathcal{N}(0,\sigma^2)$. For unit-energy BPSK at $E_b/N_0=\rho_b$ dB, $\sigma^2=(2R\,10^{\rho_b/10})^{-1}$. The channel LLR is
\begin{equation}
    m_v^{\mathrm{ch}} = \log \frac{p(y_v\mid x_v=0)} {p(y_v\mid x_v=1)} = \frac{2y_v}{\sigma^2}.
    \label{eq:channel_llr}
\end{equation}
The parity-check matrix induces a Tanner graph $\mathcal{G}=(\Vset,\Cset,\Eset)$, where $v\in\Vset$ denotes a variable node (VN), $c\in\Cset$ denotes a check node (CN), and $(v,c)\in\Eset$ if and only if $H_{c,v}=1$. We denote the number of edges by $E=|\Eset|$ and the neighborhood of a node by $\Nbh(\cdot)$. Decoding iterations are indexed by $\ell\in\{1,\ldots,\bar{\ell}\}$. The scalar variable to check (V2C) and check to variable (C2V) messages are denoted by $m_{v\to c}^{(\ell)}$ and $m_{c\to v}^{(\ell)}$, respectively; their directions are distinguished by the subscripts.

\begin{figure}[!t]
    \centering
    \captionsetup{skip=4pt}
    \captionsetup[subfigure]{skip=2pt}
    \begin{subfigure}[t]{0.8\linewidth}
        \centering
        \includegraphics[width=\linewidth]{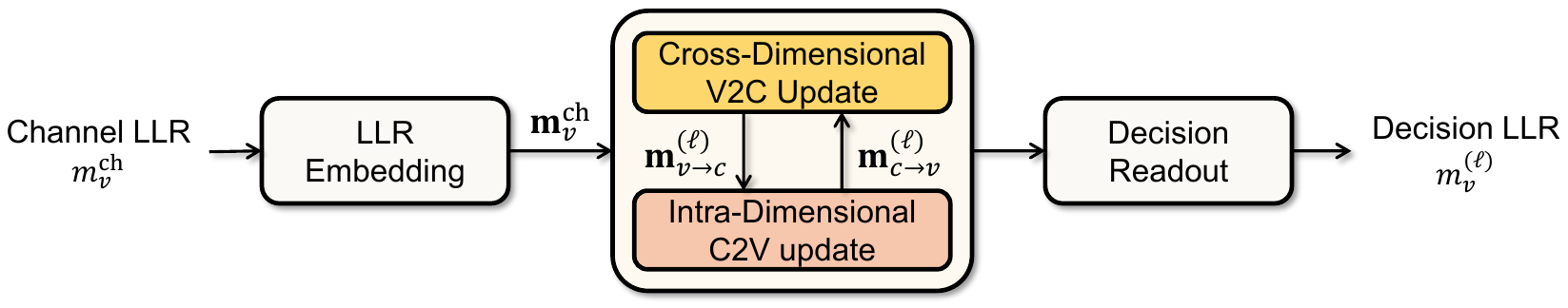}
        \caption{}
    \end{subfigure}
    \\
    \begin{subfigure}[t]{0.8\linewidth}
        \centering
        \includegraphics[width=\linewidth]{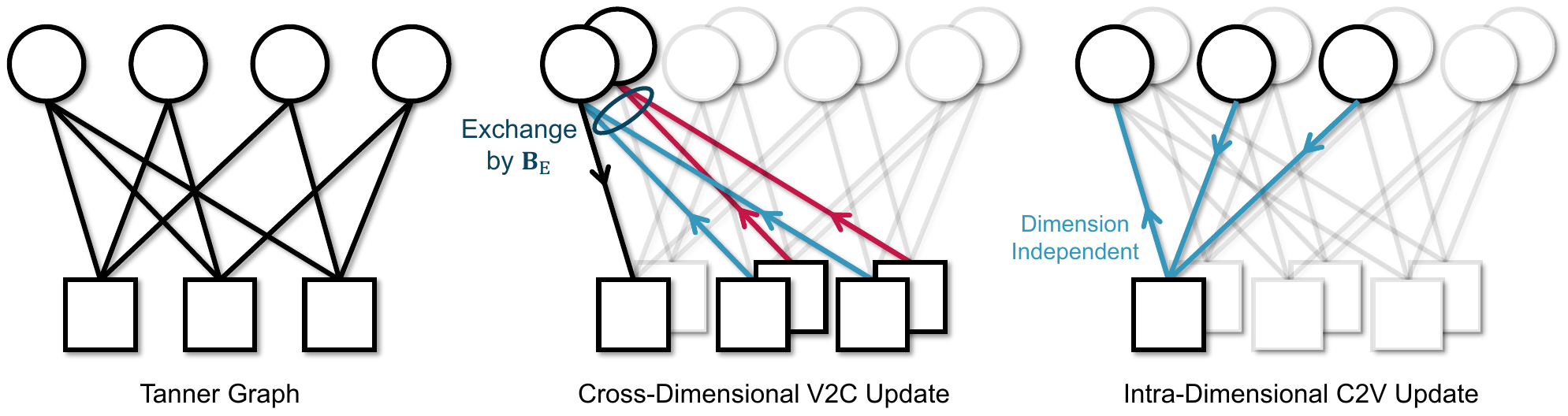}
        \caption{}
    \end{subfigure}

    \caption{Overview of E-NBP. (a) Channel LLRs are embedded into vector messages \(\mathbf m_v^{\mathrm{ch}}\), processed through V2C and C2V updates, and mapped to decision LLRs. (b) Tanner graph and message updates for \(d=2\), with overlapping layers representing the two message dimensions. Cross-dimensional V2C updates exchange information across dimensions by applying \(\mathbf B_{\mathrm E}\) to the vector of dimension-wise extrinsic message sums, whereas C2V updates operate independently in each dimension.
    }
    \label{fig:enbp_architecture}
\end{figure}

\subsection{Neural Belief Propagation}

Neural belief propagation (NBP) unfolds BP message passing into a trainable recursion by introducing learnable weights into the message updates \citep{nachmani2016learning,nachmani2018deep}. For the first V2C update at $\ell=1$, we initialize the C2V messages as $m_{c\to v}^{(0)}=0$, such that $m_{v\to c}^{(1)}=m_v^{\mathrm{ch}}$. For $\ell\in\{1,\ldots,\bar{\ell}\}$, the V2C update is
\begin{equation}
    m_{v\to c}^{(\ell)} = m_v^{\mathrm{ch}} + \sum_{c'\in\Nbh(v)\setminus\{c\}} m_{c'\to v}^{(\ell-1)}.
    \label{eq:scalar_v2c}
\end{equation}
The exclusion of the target check $c$ gives the conventional extrinsic message update. For SP decoding, we apply an iteration- and edge-specific learnable weight to each C2V message:
\begin{equation}
    m_{c\to v}^{(\ell)} = w_{c\to v}^{(\ell)} \,2\tanh^{-1}\!\left[ \prod_{v'\in\Nbh(c)\setminus\{v\}} \tanh\!\left( \frac{m_{v'\to c}^{(\ell)}}{2} \right) \right],
    \label{eq:nbp_c2v}
\end{equation}
where $w_{c\to v}^{(\ell)}$ denotes the learnable C2V weight. The decision LLR at iteration $\ell$ is
\begin{equation}
    m_v^{(\ell)} = m_v^{\mathrm{ch}} + \sum_{c\in\Nbh(v)} m_{c\to v}^{(\ell)},
    \label{eq:decision_llr}
\end{equation}
and the final hard decision is $\widehat{x}_v=\mathbf{1}[m_v^{(\bar\ell)}<0]$.

E-NBP extends this scalar recursion to vector messages, introducing cross-dimensional information exchange in the V2C update while retaining intra-dimensional weighted SP C2V operations.

\section{Embedded Neural Belief Propagation}
\label{sec:method}

\subsection{Architecture Overview and LLR Embedding}

E-NBP extends each scalar edge message to a $d$-dimensional vector,
\begin{equation}
    \mathbf m_{v\to c}^{(\ell)}
    = \bigl[m_{v\to c,1}^{(\ell)}, \ldots, m_{v\to c,d}^{(\ell)}\bigr]^{\mathsf T}
    \in \mathbb R^d,\,\,\,
    \mathbf m_{c\to v}^{(\ell)}
    = \bigl[m_{c\to v,1}^{(\ell)}, \ldots, m_{c\to v,d}^{(\ell)}\bigr]^{\mathsf T}
    \in \mathbb R^d,
\label{eq:enbp_messages}
\end{equation}
where $m_{v\to c,i}^{(\ell)}$ and $m_{c\to v,i}^{(\ell)}$ denote the $i$th components of the V2C and C2V messages at iteration $\ell$, respectively. The C2V messages are initialized as $\mathbf m_{c\to v}^{(0)}=\mathbf 0$.

E-NBP assigns each variable node $v$ a trainable embedding $\mathbf h_v\in\mathbb R^d$ and maps the scalar channel LLR $m_v^{\mathrm{ch}}$ to $\mathbf m_v^{\mathrm{ch}} =m_v^{\mathrm{ch}}\mathbf h_v\in\mathbb R^d$. For $d>1$, the embedding vectors are initialized as one plus Xavier-normal perturbations to break symmetry across message dimensions \citep{glorot2010understanding}.

Figure~\ref{fig:enbp_architecture} summarizes the E-NBP decoding flow and its two message updates. As shown in Figure~\ref{fig:enbp_architecture}(a), each channel LLR is embedded into a $d$-dimensional representation, processed through cross-dimensional V2C and intra-dimensional C2V updates, and mapped by the decision readout to a scalar decision LLR. Figure~\ref{fig:enbp_architecture}(b) first shows the underlying Tanner graph (left) and the V2C (middle) and C2V (right) updates for E-NBP with $d=2$. In the V2C and C2V panels, the overlapping graph layers represent the two message dimensions. The V2C panel shows that incoming extrinsic messages are first aggregated independently within each dimension, after which $\BE^{(\ell)}$ exchanges information across dimensions. In contrast, the C2V panel shows that the weighted SP operation is applied independently within each message dimension.

\subsection{Cross-Dimensional V2C Update}

Applied independently to each dimension, the conventional extrinsic V2C update becomes
\begin{equation}
    m_{v\to c,i}^{(\ell)} = m_{v,i}^{\mathrm{ch}} + \sum_{c'\in\Nbh(v)\setminus\{c\}} m_{c'\to v,i}^{(\ell-1)}, \qquad i=1,\ldots,d.
    \label{eq:dimensionwise_v2c}
\end{equation}
E-NBP augments this update with cross-dimensional information exchange:
\begin{equation}
    \widetilde{\mathbf m}_{v\to c}^{(\ell)} = \mathbf m_v^{\mathrm{ch}} + \BE^{(\ell)} \sum_{c'\in\Nbh(v)\setminus\{c\}} \mathbf m_{c'\to v}^{(\ell-1)} + \BS^{(\ell)} \mathbf m_{c\to v}^{(\ell-1)}.
    \label{eq:enbp_v2c}
\end{equation}
The second and third terms correspond to the \emph{extrinsic message aggregate} and \emph{self-edge feedback}, respectively. For the extrinsic message aggregate, incoming C2V messages are first summed independently within each dimension, and the resulting $d$-dimensional vector is transformed by $\BE^{(\ell)}\in\mathbb{R}^{d\times d}$ to exchange information across dimensions. The self-edge feedback reintroduces the target-edge C2V message, which is excluded from the conventional extrinsic sum, and mixes its dimensions through $\BS^{(\ell)}\in\mathbb{R}^{d\times d}$ before incorporating it into the V2C update.

Both matrices are shared across edges and learned independently at each iteration. We initialize $\BE^{(\ell)}=\mathbf I$ and $\BS^{(\ell)}=\mathbf 0$, so the V2C update initially follows the conventional BP structure without cross-dimensional information exchange. Conventional BP excludes the self-edge message to form an extrinsic V2C update. E-NBP instead exploits the self-edge messages by mixing their information across dimensions, a capability enabled by its high-dimensional message representation. A related use of self-edge information appears in memory belief propagation for quantum codes, where the self-edge message is reintroduced through a weighted inhibition term \citep{kuo2022degeneracy}.

Building on the learnable successive relaxation method of \citet{nachmani2018deep}, we update the multidimensional V2C messages using a learnable relaxation factor:
\begin{equation}
    \mathbf m_{v\to c}^{(\ell)}
    = g_{v\to c}^{(\ell)}\widetilde{\mathbf m}_{v\to c}^{(\ell)}
    + \left(1-g_{v\to c}^{(\ell)}\right)\mathbf m_{v\to c}^{(\ell-1)}.
    \label{eq:enbp_sr}
\end{equation}
Here, $g_{v\to c}^{(\ell)}$ is a learnable relaxation factor associated with each Tanner edge and shared across the $d$ message dimensions. We set $\mathbf m_{v\to c}^{(0)}=\mathbf 0$ and initialize $g_{v\to c}^{(\ell)}=1$. The relaxation factors are projected to $[0,2]$ after each optimization step.

\subsection{Intra-Dimensional C2V Update and Decision Readout}

The C2V update applies the NBP-weighted SP operation independently to each message dimension:
\begin{equation}
    m_{c\to v,i}^{(\ell)} = w_{c\to v,i}^{(\ell)} \,2\tanh^{-1}\!\left[ \prod_{v'\in\Nbh(c)\setminus\{v\}} \tanh\!\left( \frac{m_{v'\to c,i}^{(\ell)}}{2} \right) \right], \qquad i=1,\ldots,d.
    \label{eq:enbp_c2v}
\end{equation}
The weight $w_{c\to v,i}^{(\ell)}$ is learned independently for each iteration, Tanner edge, and message dimension and is initialized to one. The SP C2V update is typically more computationally demanding than the V2C summation because it involves products and nonlinear operations over the incoming messages, with the computational burden increasing as the CN degree grows. E-NBP therefore performs the C2V update independently in each message dimension, so that the number of incoming messages processed by each CN remains the same as in the original Tanner graph within each dimension. This design limits the increase in C2V complexity to linear scaling with the message dimension.

After each C2V update, an iteration-specific readout maps the accumulated $d$-dimensional messages to the decision LLR:
\begin{equation}
    m_v^{(\ell)} = \mathbf r^{(\ell)} \cdot \left( \mathbf m_v^{\mathrm{ch}} + \sum_{c\in\Nbh(v)} \mathbf m_{c\to v}^{(\ell)} \right), \qquad \mathbf r^{(\ell)}\in\mathbb R^d.
    \label{eq:enbp_readout}
\end{equation}
The readout is shared across variable nodes, initialized as $r_i^{(\ell)}=1/d$, and learned independently at each iteration. The final hard decision is $\widehat{x}_v=\mathbf{1}[m_v^{(\bar\ell)}<0]$.

Following \citet{nachmani2018deep}, we employ a multi-loss objective that averages the binary cross-entropy over bits and iterations:
\begin{equation}
    \mathcal L = -\frac{1}{n\bar\ell} \sum_{\ell=1}^{\bar\ell} \sum_{v=1}^{n} \log\left(\operatorname{sigmoid} \!\left( (-1)^{x_v} m_v^{(\ell)} \right)\right).
    \label{eq:training_objective}
\end{equation}

\section{Experiments}
\label{sec:experiments}

\subsection{Experimental Setup}
\label{sec:experimental_setup}

\paragraph{Codes and channel.}
Following the ECCT and CrossMPT benchmarks \citep{choukroun2022ecct,park2025crossmpt}, we evaluate BCH, polar and LDPC codes using parity-check matrices from \citet{helmling2019database}. The long-code experiments use WiMAX LDPC$(576,432)$, WiMAX LDPC$(1056,880)$, and WiMAX LDPC$(2304,1920)$ from the IEEE 802.16 standard \citep{ieee802162009}. We use BPSK transmission over AWGN.

\paragraph{Baselines and decoder settings.}

We compare E-NBP with BP, NBP, GNN, ECCT, CrossMPT, and EfficientMPT \citep{nachmani2016learning,nachmani2018deep,cammerer2022gnn,choukroun2022ecct,park2025crossmpt,park2026efficientmpt}. For short codes in Fig.~\ref{fig:short_code_curves}, E-NBP uses message dimension $d=64$ and $\bar{\ell}=12$ iterations, while for long codes in Fig.~\ref{fig:long_code_curves}, it uses $d=128$ and $\bar{\ell}=10$. We evaluate BP and NBP using the same number of iterations as E-NBP for the main short-code comparison. The GNN decoder is trained and evaluated using its public implementation.
For the Transformer-based decoders (ECCT, CrossMPT, and EfficientMPT), we follow their recommended configurations, using embedding dimension $d=128$ with $N=6$ layers for short codes and $N=10$ layers for long codes. Reference results for ECCT and CrossMPT are taken from \citet{park2025crossmpt}, while EfficientMPT results combine published values with additional evaluations using its official implementation. Other analysis-specific configurations are stated alongside the corresponding experiments.

\paragraph{Training and evaluation.}
E-NBP is trained offline using samples drawn from an $E_b/N_0$ range of 3 to 7~dB. We use Adam \citep{kingma2015adam} with mini-batches of 128 frames and 1000 mini-batches per epoch. Code-specific training settings are detailed in Table~\ref{tab:enbp_parameterization} and the accompanying text. At each test SNR, we evaluate decoding performance using randomly generated codewords until both at least $10^5$ frames and 300 frame errors have been observed, or until $10^9$ frames have been evaluated, whichever occurs first. Reported SNR gains are obtained by linear interpolation in log-BER.

\subsection{Decoding Performance}
\label{sec:decoding_performance}

\begin{figure*}[t]
    \centering
    \centering
    \begin{subfigure}[t]{0.32\textwidth}
        \centering
        \includegraphics[width=\textwidth]{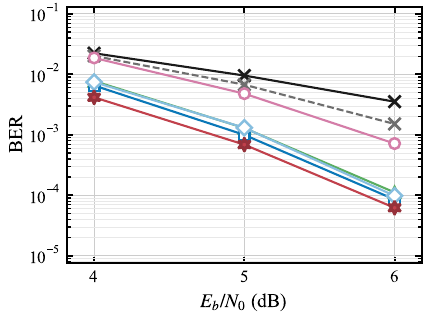}
        \par\vspace{1pt}\makebox[\linewidth][c]{\hspace*{0.147400\linewidth}\footnotesize\textbf{(a)}}
    \end{subfigure}\hfill
    \begin{subfigure}[t]{0.32\textwidth}
        \centering
        \includegraphics[width=\textwidth]{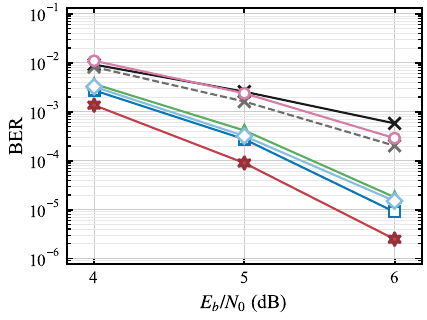}
        \par\vspace{1pt}\makebox[\linewidth][c]{\hspace*{0.147400\linewidth}\footnotesize\textbf{(b)}}
    \end{subfigure}\hfill
    \begin{subfigure}[t]{0.32\textwidth}
        \centering
        \includegraphics[width=\textwidth]{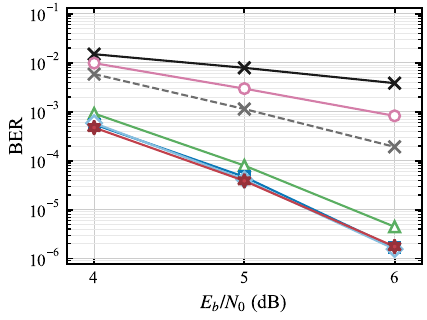}
        \par\vspace{1pt}\makebox[\linewidth][c]{\hspace*{0.147400\linewidth}\footnotesize\textbf{(c)}}
    \end{subfigure}
    \begin{subfigure}[t]{0.32\textwidth}
        \centering
        \includegraphics[width=\textwidth]{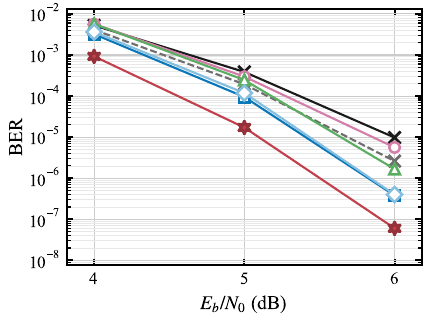}
        \par\vspace{1pt}\makebox[\linewidth][c]{\hspace*{0.147400\linewidth}\footnotesize\textbf{(d)}}
    \end{subfigure}\hfill
    \begin{subfigure}[t]{0.32\textwidth}
        \centering
        \includegraphics[width=\textwidth]{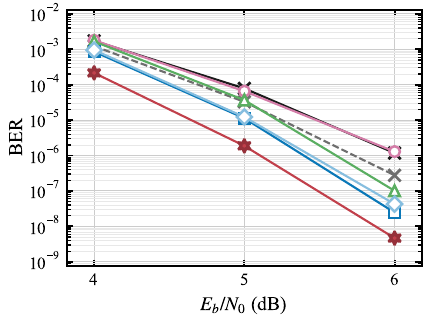}
        \par\vspace{1pt}\makebox[\linewidth][c]{\hspace*{0.147400\linewidth}\footnotesize\textbf{(e)}}
    \end{subfigure}\hfill
    \begin{subfigure}[t]{0.32\textwidth}
        \centering
        \includegraphics[width=\textwidth]{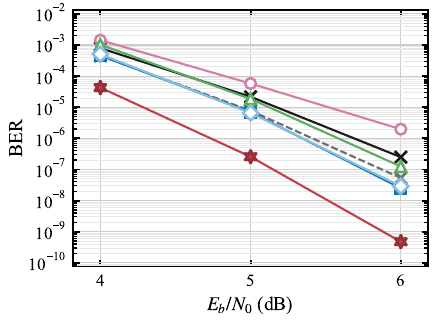}
        \par\vspace{1pt}\makebox[\linewidth][c]{\hspace*{0.147400\linewidth}\footnotesize\textbf{(f)}}
    \end{subfigure}
    \par\vspace{0.10em}
    \includegraphics[width=0.82\textwidth]{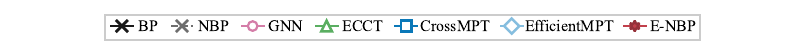}\par\vspace{-0.25em}
    \caption{BER performance at $E_b/N_0\in\{4,5,6\}$ dB: (a) BCH$(63,36)$, (b) BCH$(63,45)$, (c) Polar$(64,32)$, (d) LDPC$(121,60)$, (e) LDPC$(121,70)$, and (f) CCSDS$(128,64)$.}
    \label{fig:short_code_curves}
\end{figure*}
\begin{figure*}[t]
    \centering
    \captionsetup{justification=raggedright,singlelinecheck=false}
    \begin{subfigure}[t]{0.32\textwidth}
        \centering
        \includegraphics[width=\textwidth]{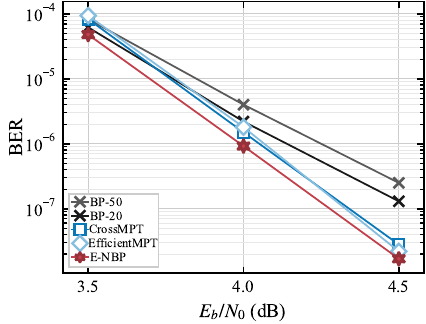}
        \par\vspace{1pt}\makebox[\linewidth][c]{\hspace*{0.145385\linewidth}\footnotesize\textbf{(a)}}
    \end{subfigure}\hfill
    \begin{subfigure}[t]{0.32\textwidth}
        \centering
        \includegraphics[width=\textwidth]{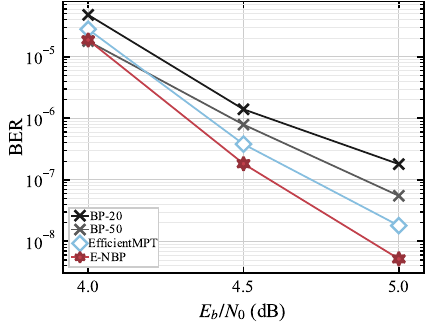}
        \par\vspace{1pt}\makebox[\linewidth][c]{\hspace*{0.145385\linewidth}\footnotesize\textbf{(b)}}
    \end{subfigure}\hfill
    \begin{subfigure}[t]{0.32\textwidth}
        \centering
        \includegraphics[width=\textwidth]{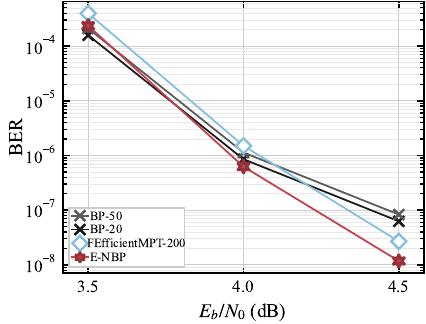}
        \par\vspace{1pt}\makebox[\linewidth][c]{\hspace*{0.145385\linewidth}\footnotesize\textbf{(c)}}
    \end{subfigure}
    \caption{BER comparison for long codes: (a) WiMAX LDPC$(576,432)$, (b) WiMAX LDPC$(1056,880)$, and (c) WiMAX LDPC$(2304,1920)$. FEfficientMPT-200 denotes the EfficientMPT model fine-tuned for 200 epochs \citep{park2026efficientmpt}.}
    \label{fig:long_code_curves}
\end{figure*}
As shown in Figure~\ref{fig:short_code_curves}, E-NBP achieves lower BER than the evaluated Transformer-based decoders on both BCH codes and both LDPC codes across the evaluated SNRs, while remaining competitive on Polar$(64,32)$.
On BCH$(63,45)$ at 5~dB, E-NBP reduces BER by more than one order of magnitude relative to NBP, the BP-based baseline without message embedding. Compared with CrossMPT, the strongest Transformer baseline on this code, E-NBP achieves a 67.4\% BER reduction at 5~dB and provides an SNR gain of 0.36~dB at a BER of $10^{-5}$. The performance gap becomes even larger on CCSDS$(128,64)$: at 6~dB, E-NBP achieves more than a two-order-of-magnitude BER reduction over NBP and BER reductions of 98.1\% and 98.4\% relative to CrossMPT and EfficientMPT, respectively. At a BER of $10^{-7}$, E-NBP provides SNR gains of 0.60~dB and 0.62~dB over CrossMPT and EfficientMPT, respectively. On Polar$(64,32)$, E-NBP also addresses a key limitation of conventional BP on dense code structures, achieving performance comparable to CrossMPT.

\begin{samepage}
Furthermore, E-NBP extends its performance advantage to long codes, as shown in Figure~\ref{fig:long_code_curves}.
On WiMAX LDPC$(1056,880)$ at 5~dB, E-NBP reduces BER by 71.2\% relative to EfficientMPT.
These results demonstrate the effectiveness of E-NBP across short and long codes, including a practical LDPC code of length 2304.
\par
\end{samepage}

\subsection{Complexity Analysis}
\label{sec:complexity}

At each decoding iteration, E-NBP applies the two $d\times d$ transformations $\BE^{(\ell)}$ and $\BS^{(\ell)}$ to the vector messages associated with each Tanner edge. These edge-wise matrix--vector operations result in a dominant arithmetic complexity of $\mathcal{O}\!\left(\bar\ell E d^2\right)$, where $E$ is the number of Tanner edges. For sparse code families with $E=\mathcal{O}(n)$, E-NBP therefore retains linear complexity in the block length when the message dimension and number of iterations are fixed.

\begin{figure*}[t]
    \centering
    \begin{subfigure}[b]{0.49\textwidth}
        \centering
        \includegraphics[width=\linewidth]{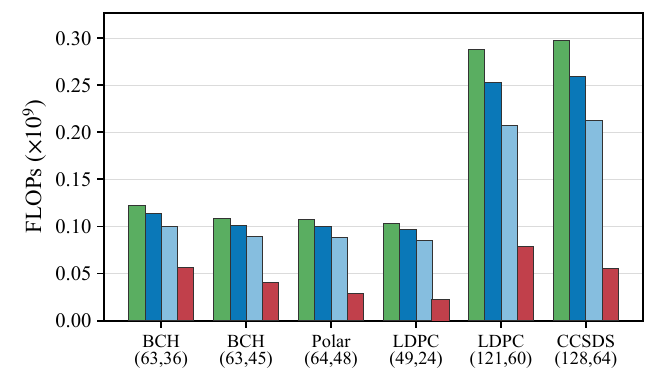}
        \par\vspace{1pt}\makebox[\linewidth][c]{\hspace*{0.145000\linewidth}\footnotesize\textbf{(a)}}
    \end{subfigure}\hfill
    \begin{subfigure}[b]{0.49\textwidth}
        \centering
        \includegraphics[width=\linewidth]{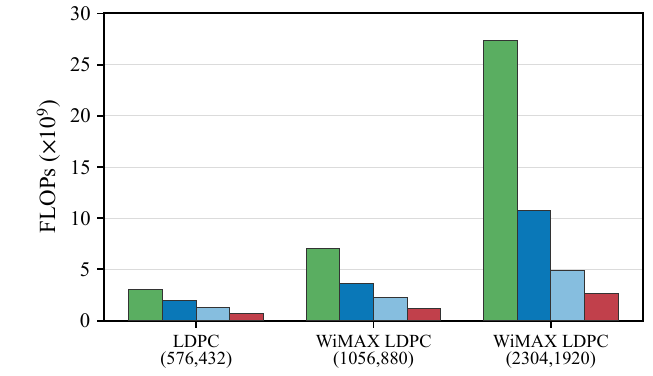}
        \par\vspace{1pt}\makebox[\linewidth][c]{\hspace*{0.145000\linewidth}\footnotesize\textbf{(b)}}
    \end{subfigure}
    \par\vspace{0.35em}
    \begin{subfigure}[t]{0.49\textwidth}
        \centering
        \includegraphics[width=\linewidth]{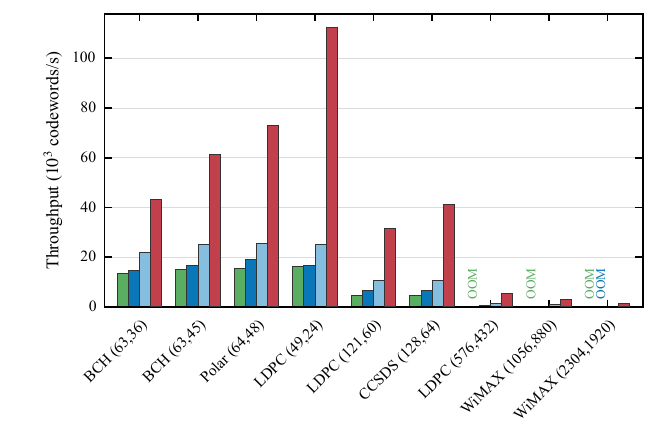}
        \par\vspace{1pt}\makebox[\linewidth][c]{\hspace*{0.145000\linewidth}\footnotesize\textbf{(c)}}
    \end{subfigure}\hfill
    \begin{subfigure}[t]{0.49\textwidth}
        \centering
        \includegraphics[width=\linewidth]{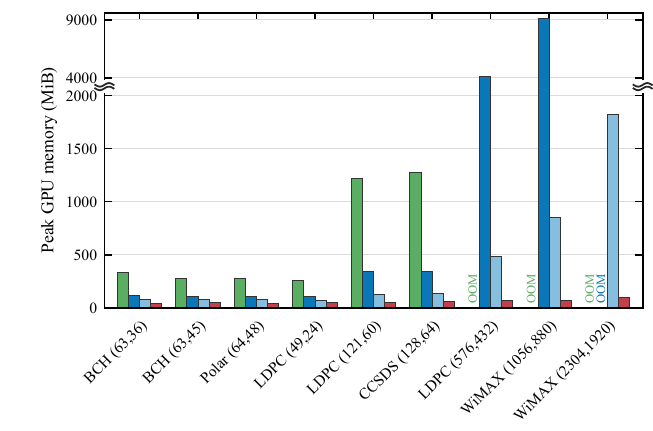}
        \par\vspace{1pt}\makebox[\linewidth][c]{\hspace*{0.145000\linewidth}\footnotesize\textbf{(d)}}
    \end{subfigure}
    \par\vspace{0.10em}
    \includegraphics[width=0.50\textwidth]{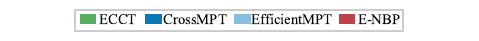}
    \par\vspace{-0.25em}
    \caption{Computational cost comparison. FLOPs for (a) short codes with E-NBP $(12,64)$ and Transformer-based decoders $(6,128)$, and (b) long codes with $(10,128)$ for all models. (c) Inference throughput and (d) peak allocated GPU memory for the codes in (a)--(b), measured on an NVIDIA RTX A5500 with an effective batch size of 128. Configurations denote (iterations/layers, dimension); OOM denotes an out-of-memory run.}
    \label{fig:complexity_scaling}
\end{figure*}

Figure~\ref{fig:complexity_scaling} compares the FLOPs of E-NBP and Transformer-based decoders for short codes in panel (a) and long codes in panel (b). For short codes, E-NBP reduces FLOPs by 55.3\% on BCH$(63,45)$ and 73.7\% on CCSDS$(128,64)$ relative to EfficientMPT, the most computationally efficient Transformer baseline. Compared with ECCT, E-NBP achieves FLOPs reductions ranging from 53.5\% to 81.2\% across the evaluated short codes. For long codes, E-NBP continues to provide substantial computational savings, reducing FLOPs by 44.9\%--46.3\% relative to EfficientMPT and by 75.8\%--90.3\% relative to ECCT. Further calculation details are provided in Appendix~\ref{app:complexity_parameters}.

Figures~\ref{fig:complexity_scaling}(c)--(d) compare inference throughput and peak GPU memory measured on an NVIDIA RTX A5500 with a batch size of 128. E-NBP achieves higher throughput and lower peak GPU memory than the evaluated Transformer implementations. On BCH$(63,45)$, E-NBP achieves $2.45\times$ higher throughput and reduces peak GPU memory by 41.4\% relative to EfficientMPT.

\section{Analysis and Ablation Studies}
\label{sec:analysis}

\subsection{Iteration--Dimension Analysis}
\label{sec:analysis_performance_region}

\begin{figure*}[t]
    \centering
    \begin{subfigure}[t]{0.49\textwidth}
        \centering
        \includegraphics[width=\linewidth]{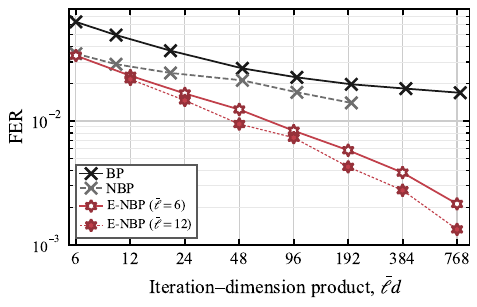}
        \par\vspace{1pt}\makebox[\linewidth][c]{\hspace*{0.130000\linewidth}\footnotesize\textbf{(a)}}
    \end{subfigure}\hfill
    \begin{subfigure}[t]{0.49\textwidth}
        \centering
        \includegraphics[width=\linewidth]{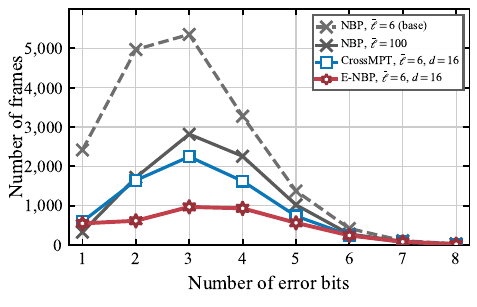}
        \par\vspace{1pt}\makebox[\linewidth][c]{\hspace*{0.130000\linewidth}\footnotesize\textbf{(b)}}
    \end{subfigure}
    \par\vspace{0.35em}
    \begin{subfigure}[t]{1.0\textwidth}
        \centering
        \includegraphics[width=\linewidth]{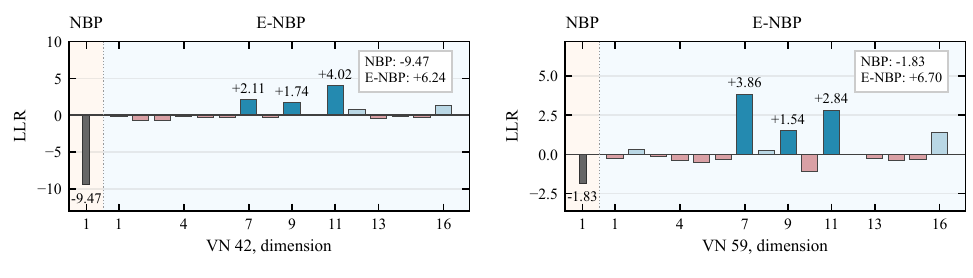}
        \par\vspace{1pt}\makebox[\linewidth][c]{\footnotesize\textbf{(c)}}
    \end{subfigure}
    \caption{BCH$(63,45)$ decoding at 5~dB: (a) FER versus iteration--dimension product; (b) residual-error distributions on NBP-6 failure frames; (c) dimension-wise contributions recovering VN42 and VN59.}
    \label{fig:bch_budget_and_residual}
\end{figure*}

The message-processing capacity of E-NBP can be increased along two axes: additional decoding iterations provide repeated message refinement, whereas a larger message dimension enriches the representation processed at each iteration. To examine these effects on a common structural axis, Figure~\ref{fig:bch_budget_and_residual}~(a) uses the iteration--dimension product $\bar{\ell}d$. For scalar BP and NBP, $d=1$, so this product reduces to the number of decoding iterations. We report FER on BCH$(63,45)$ at 5 dB for BP with up to 800 iterations, NBP with up to 200 iterations, and E-NBP dimension sweeps with $\bar{\ell}\in\{6,12\}$. NBP with 400 or more iterations could not be trained under the same hyperparameter settings due to gradient explosion.

Both additional scalar-message iterations and higher-dimensional E-NBP messages improve decoding performance. Across the shared iteration--dimension products, the E-NBP configuration with $\bar{\ell}=12$ generally improves upon that with $\bar{\ell}=6$, showing that the allocation between iterative refinement and message representation affects decoding performance. More importantly, both E-NBP configurations achieve lower FER than BP and NBP achieve even with substantially more iterations, indicating that vector-message processing provides a complementary source of gain beyond repeated scalar-message updates.

To examine how these performance gains translate into the recovery of decoding failures, Figure~\ref{fig:bch_budget_and_residual}(b) compares the residual-error distributions on frames that NBP with $\bar{\ell}=6$ (denoted by NBP-6) fails to decode. From a common test set of 500,000 received frames, we select the 17,935 frames that NBP-6 fails to decode and evaluate NBP-6, NBP-100, CrossMPT, and E-NBP. NBP-100 uses 100 iterations, whereas CrossMPT/E-NBP use six layers/iterations, respectively, with $d=16$. On this failure set, NBP-100 recovers 52.5\% of the frames, CrossMPT recovers 60.0\%, and E-NBP recovers 77.9\%. E-NBP achieves the highest recovery rate and, in particular, reduces the number of frames with two to five residual bit errors. Such low-weight residual errors are commonly observed in trapping-set-related decoding failures \citep{richardson2003errorfloors,kwak2025boosted}, and information recirculating through short cycles can reinforce incorrect beliefs \citep{nachmani2018deep}.

Figure~\ref{fig:bch_budget_and_residual}(c) compares NBP and E-NBP with $d=16$ after the same six decoding iterations on a BCH$(63,45)$ frame in which VN42 and VN59 share CN1 and CN3, forming the 4-cycle $v_{42}\!\to c_1\!\to v_{59}\!\to c_3\!\to v_{42}$. Although the scalar V2C update in Eq.~\eqref{eq:scalar_v2c} excludes direct feedback from the target CN, information can still return through this cycle. In this frame, the aggregate from the CNs shared by the two VNs favors the incorrect decisions, and both bits remain incorrect under NBP. To examine how E-NBP recovers these bits, the figure contrasts the NBP decision LLRs with the dimension-wise contributions to the E-NBP readout in Eq.~\eqref{eq:enbp_readout}, including channel and incoming CN messages. Values are sign-aligned by $(-1)^{x_v}$ so that positive values favor the correct bit; the two panels use separate vertical scales.

NBP passes a scalar message along each edge and combines incoming messages to form its final decision. In contrast, E-NBP passes a $d$-dimensional vector message along each edge and combines information across dimensions through $\BE$ and $\BS$ in Eq.~\eqref{eq:enbp_v2c}. The final contributions from individual dimensions are summed by the readout in Eq.~\eqref{eq:enbp_readout}, allowing contributions favoring the correct decision to outweigh those favoring an incorrect decision. Figure~\ref{fig:bch_budget_and_residual}(c) illustrates these dimension-wise contributions in a concrete recovery case.

NBP's final LLRs for VN42 and VN59 are $-9.47$ and $-1.83$, respectively, indicating incorrect decisions for both bits. In E-NBP, each final LLR is obtained by summing the contributions of all 16 dimensions. Dimensions 7, 9, and 11 contribute a total of $+7.86$ for VN42 and $+8.23$ for VN59, outweighing the negative contributions summed over the remaining 13 dimensions, $-1.62$ and $-1.53$, respectively. The resulting final LLRs are therefore $+6.24$ and $+6.70$, correctly recovering both bits. This example illustrates how complementary dimension-wise contributions can resolve errors that persist under scalar NBP. The contributing dimensions can vary across frames and iterations; Appendix~\ref{app:readout_analysis} further examines their evolution in a separate low-weight error case.

\subsection{Component Ablation}
\label{sec:component_gains}

We evaluate the contributions of the multidimensional message representation and the two V2C transformations on BCH$(63,45)$. Starting from scalar NBP, we successively introduce LLR embedding into vector messages, $\BE$ for the extrinsic message aggregate, and $\BS$ for the self-edge feedback. All variants are trained and evaluated using $\bar{\ell}=6$, and the multidimensional configurations use $d=128$. The embedding-only E-NBP fixes $\BE=\mathbf I$ and $\BS=\mathbf 0$, so the message dimensions propagate independently after LLR embedding and are combined only by the learned readout.

\begin{table}[H]
    \centering
    \caption{Component-wise gains on BCH$(63,45)$. Check marks indicate enabled components, and Embedding denotes the LLR embedding into vector messages. The configuration without any enabled components corresponds to scalar NBP. Gain is the relative BER reduction from the preceding configuration at the same SNR.}
    \label{tab:component_ablation}
    \footnotesize
    \setlength{\tabcolsep}{3pt}
    \begin{tabular*}{\linewidth}{@{\extracolsep{\fill}}ccc cc cc cc@{}}
        \toprule
        \multicolumn{3}{c}{Components}
        & \multicolumn{2}{c}{4 dB}
        & \multicolumn{2}{c}{5 dB}
        & \multicolumn{2}{c}{6 dB} \\
        \cmidrule(lr){1-3}
        \cmidrule(lr){4-5}
        \cmidrule(lr){6-7}
        \cmidrule(lr){8-9}
        Embedding & $\BE$ & $\BS$
        & BER & Gain & BER & Gain & BER & Gain \\
        \midrule
        $\times$ & $\times$ & $\times$
        & $8.33{\times}10^{-3}$ & ---
        & $1.61{\times}10^{-3}$ & ---
        & $1.80{\times}10^{-4}$ & --- \\
        \yes & $\times$ & $\times$
        & $2.53{\times}10^{-3}$ & 69.6\%
        & $3.38{\times}10^{-4}$ & 79.0\%
        & $2.13{\times}10^{-5}$ & 88.2\% \\
        \yes & \yes & $\times$
        & $2.26{\times}10^{-3}$ & 10.7\%
        & $2.00{\times}10^{-4}$ & 40.8\%
        & $9.61{\times}10^{-6}$ & 54.9\% \\
        \yes & \yes & \yes
        & $2.09{\times}10^{-3}$ & 7.5\%
        & $1.88{\times}10^{-4}$ & 6.0\%
        & $8.78{\times}10^{-6}$ & 8.6\% \\
        \bottomrule
    \end{tabular*}
\end{table}

The embedding-only configuration substantially improves upon scalar NBP, and the extrinsic transformation $\BE$ further lowers BER through cross-dimensional information exchange. The self-edge transformation $\BS$ complements this processing by further reducing the errors that remain after embedding and extrinsic transformation. At 6~dB, $\BS$ lowers BER from $9.61\times10^{-6}$ to $8.78\times10^{-6}$, improving decoding performance even in this low-BER regime. The complete configuration achieves the lowest BER at all three evaluated SNRs.
\section{Conclusion}
\label{sec:conclusion}

BP decoders achieve strong performance with low computational complexity through iterative message passing for long and sparse codes, but their performance can be limited on short or dense codes. To address this limitation, we proposed E-NBP, which brings the embedding principle of Transformer-based decoders into BP by extending scalar messages to high-dimensional vector representations. These additional message dimensions enable richer beliefs to be formed and propagated, allowing E-NBP to surpass the performance reached by scalar BP even with substantially more iterations and to outperform Transformer-based decoders without relying on attention. At the same time, E-NBP retains BP-style message updates, resulting in substantially lower computational cost than Transformer-based decoders.
 
The strong performance of E-NBP across BCH, polar, and LDPC codes suggests three broader implications. First, high-dimensional message representations can extend BP toward more universal decoding across diverse code structures. Second, message dimension provides a new design axis for BP decoders beyond simply increasing the number of iterations or introducing learnable message weights. Third, strong neural decoding performance does not necessarily require attention: with sufficiently expressive high-dimensional messages, conventional BP-style updates can be enough. In this sense, we suggest that \emph{belief propagation is all you need}.
\newpage

\subsection*{AI Use Statement}
We did not use generative AI tools for any task that requires disclosure
under the ICLR 2027 AI Policy for Authors. The research questions,
the design of E-NBP and of the experiments, the implementation,
the complexity and FLOPs analyses, and the analysis and interpretation
of all results are the authors' own work and were carried out without
generative AI assistance. Generative AI tools were used only to aid
and polish the writing: to improve the grammar, clarity, and readability
of text written by the authors, and to assist with formatting and
organizing the manuscript in \LaTeX{}. Every AI-suggested edit was
reviewed by the authors before being accepted, and no experimental
results, technical claims, mathematical derivations, or references
were introduced by these tools. We take responsibility for the final
content of this work, including text, claims, and artifacts produced
with the aid of generative AI.

\subsection*{Ethics Statement}
This work studies simulated channel decoding and does not involve human participants, personal data, or deployment decisions. Its potential benefits and risks arise from the broader use of reliable and computationally efficient communication systems.

\subsection*{Reproducibility Statement}
The model equations specify the message updates and parameter sharing. Section~\ref{sec:experimental_setup} and Appendix~\ref{app:additional_performance} describe training, evaluation, and the provenance of reference results. Appendices~\ref{app:complexity_parameters} and \ref{app:graph_representation} specify the complexity and graph protocols; Appendix~\ref{app:readout_analysis} describes the readout analysis.

\appendix

\newpage

\section{Experimental Settings and Additional Short-Code Results}
\label{app:additional_performance}
\label{app:experimental_details}

\begin{table}[t]
\centering
\captionsetup{skip=3pt}
\caption{E-NBP parameterization and training settings.}
\label{tab:enbp_parameterization}
\footnotesize
\setlength{\tabcolsep}{4pt}
\renewcommand{\arraystretch}{1.1}
\setlength{\aboverulesep}{0pt}
\setlength{\belowrulesep}{0pt}
\setlength{\extrarowheight}{0pt}
\begin{tabularx}{0.90\textwidth}{
@{}
>{\centering\arraybackslash}p{0.34\textwidth}|
>{\centering\arraybackslash}X|
>{\centering\arraybackslash}X
@{}}
\toprule
\textbf{Parameter} & \textbf{Shape} & \textbf{Initialization} \\
\midrule
LLR embedding $\mathbf h_v$
& $n\times d$ & $1+$ Xavier-normal \\
Extrinsic transformation $\BE^{(\ell)}$
& $\bar\ell\times d\times d$ & $\mathbf I$ \\
Self-feedback transformation $\BS^{(\ell)}$
& $\bar\ell\times d\times d$ & $\mathbf 0$ \\
C2V weights $w_{c\to v,i}^{(\ell)}$
& $\bar\ell\times E\times d$ & $1$ \\
Relaxation factors $g_{v\to c}^{(\ell)}$
& $\bar\ell\times E$ & $1$ \\
Readout $\mathbf r^{(\ell)}$
& $\bar\ell\times d$ & $1/d$ \\
\midrule
\textbf{Hyperparameter}
& \multicolumn{2}{c@{}}{\textbf{Setting}} \\
\midrule
Iterations / dimension
& \multicolumn{2}{c@{}}{Short: $(12,64)$; long: $(10,128)$} \\
Optimizer
& \multicolumn{2}{c@{}}{Adam} \\
Training epochs
& \multicolumn{2}{c@{}}{Short: 1,000; long: 50} \\
Batch size
& \multicolumn{2}{c@{}}{128 frames} \\
Batches per epoch
& \multicolumn{2}{c@{}}{1,000} \\
Learning rate: short codes
& \multicolumn{2}{c@{}}{Cosine decay~\citep{loshchilov2017sgdr}, $10^{-3}\to10^{-5}$} \\
Learning rate: long codes
& \multicolumn{2}{c@{}}{Constant, $10^{-3}$} \\
Training $E_b/N_0$
& \multicolumn{2}{c@{}}{3--7 dB} \\
\bottomrule
\end{tabularx}
\end{table}
\paragraph{Parameterization and training settings.}
Table~\ref{tab:enbp_parameterization} summarizes the trainable parameters and the settings used in the main short- and long-code performance comparisons. Both short- and long-code models are trained using randomly generated codewords. All iteration-indexed parameters are unshared across $\ell$. The total parameter count is $nd+\bar\ell d+2\bar\ell d^2+\bar\ell Ed+\bar\ell E$. For BCH$(63,45)$ with $E=368$, $\bar\ell=12$, and $d=64$, this gives 390,144 trainable parameters.

The component ablation uses $\bar\ell=6$ and $d=128$ for the vector-message variants, with successive relaxation disabled for all variants. The residual-error analysis uses $(\bar\ell,d)=(6,16)$ for E-NBP. The iteration--dimension study uses the configurations specified in the corresponding experiment.

\begin{table}[!ht]
    \captionsetup{justification=raggedright,singlelinecheck=false}
    \centering
    \caption{Short-code $-\ln(\mathrm{BER})$ comparison with BP-derived decoders at $E_b/N_0=4,5,6$ dB.}
    \label{tab:appendix_bp_derived}
    \scriptsize
    \setlength{\tabcolsep}{1.5pt}
    \begin{tabular}{@{}lc*{4}{@{}p{16pt}@{}r@{\hspace{2pt}}r@{\hspace{2pt}}r}@{}}
        \toprule
        \multirow{2}{*}{Family}
        & \multirow{2}{*}{Code}
        & & \multicolumn{3}{@{}c@{}}{BP}
        & & \multicolumn{3}{@{}c@{}}{Hyp-BP}
        & & \multicolumn{3}{@{}c@{}}{AR-BP}
        & & \multicolumn{3}{@{}c@{}}{E-NBP} \\
        \cmidrule(lr){4-6}
        \cmidrule(lr){8-10}
        \cmidrule(lr){12-14}
        \cmidrule(lr){16-18}
        & & & 4 dB & 5 dB & 6 dB
          & & 4 dB & 5 dB & 6 dB
          & & 4 dB & 5 dB & 6 dB
          & & 4 dB & 5 dB & 6 dB \\
        \midrule
        BCH & $(31,16)$ & & 4.63 & 5.88 & 7.60 & & 5.05 & 6.64 & 8.80 & & \underline{5.48} & \underline{7.37} & \underline{9.60} & & \textbf{7.04} & \textbf{9.52} & \textbf{12.44} \\
        BCH & $(63,36)$ & & 4.03 & 5.42 & 7.26 & & 4.29 & 5.91 & 8.01 & & \underline{4.57} & \underline{6.39} & \underline{8.92} & & \textbf{5.48} & \textbf{7.28} & \textbf{9.69} \\
        BCH & $(63,45)$ & & 4.36 & 5.55 & 7.26 & & 4.64 & 6.27 & 8.51 & & \underline{4.97} & \underline{6.90} & \underline{9.41} & & \textbf{6.60} & \textbf{9.32} & \textbf{12.90} \\
        BCH & $(63,51)$ & & 4.50 & 5.82 & 7.42 & & 4.80 & 6.44 & 8.58 & & \underline{5.17} & \underline{7.16} & \underline{9.53} & & \textbf{6.02} & \textbf{8.23} & \textbf{11.55} \\
        \midrule
        Polar & $(64,32)$ & & 4.26 & 5.38 & 6.50 & & 4.59 & 6.10 & 7.69 & & \underline{5.57} & \underline{7.43} & \underline{9.82} & & \textbf{7.65} & \textbf{10.16} & \textbf{13.25} \\
        Polar & $(64,48)$ & & 4.74 & 5.94 & 7.42 & & 4.92 & 6.44 & 8.39 & & \underline{5.41} & \underline{7.19} & \underline{9.30} & & \textbf{6.49} & \textbf{8.48} & \textbf{11.09} \\
        Polar & $(128,86)$ & & 4.49 & 5.65 & 6.97 & & 4.95 & 6.84 & 9.28 & & \underline{5.39} & \underline{7.37} & \underline{10.13} & & \textbf{7.60} & \textbf{10.83} & \textbf{14.57} \\
        Polar & $(128,96)$ & & 4.61 & 5.79 & 7.08 & & 4.94 & 6.76 & 9.09 & & \underline{5.27} & \underline{7.44} & \underline{10.20} & & \textbf{7.06} & \textbf{9.87} & \textbf{12.63} \\
        \midrule
        LDPC & $(49,24)$ & & 6.23 & 8.19 & 11.72 & & 6.23 & 8.54 & 11.95 & & \underline{6.58} & \underline{9.39} & \underline{12.39} & & \textbf{7.73} & \textbf{10.83} & \textbf{14.47} \\
        LDPC & $(121,60)$ & & 4.82 & 7.21 & 10.87 & & \underline{5.22} & 8.29 & 13.00 & & \underline{5.22} & \underline{8.31} & \underline{13.07} & & \textbf{6.98} & \textbf{10.97} & \textbf{16.62} \\
        LDPC & $(121,70)$ & & 5.88 & 8.76 & 13.04 & & 6.39 & 9.81 & 14.04 & & \underline{6.45} & \underline{10.01} & \underline{14.77} & & \textbf{8.44} & \textbf{13.19} & \textbf{19.18} \\
        LDPC & $(121,80)$ & & 6.66 & 9.82 & 13.98 & & 6.95 & 10.68 & 15.80 & & \underline{7.22} & \underline{11.03} & \underline{15.90} & & \textbf{9.44} & \textbf{14.47} & \textbf{20.77} \\
        \midrule
        MacKay & $(96,48)$ & & 6.84 & 9.40 & 12.57 & & 7.19 & 10.02 & 13.16 & & \underline{7.43} & \underline{10.65} & \underline{14.65} & & \textbf{9.71} & \textbf{13.23} & \textbf{16.12} \\
        CCSDS & $(128,64)$ & & 6.55 & 9.65 & 13.78 & & 6.99 & 10.57 & 15.27 & & \underline{7.25} & \underline{10.99} & \underline{16.36} & & \textbf{10.06} & \textbf{15.18} & \textbf{21.46} \\
        Turbo & $(132,40)$ & & \underline{2.94} & \underline{3.31} & \underline{3.57} & & -- & -- & -- & & -- & -- & -- & & \textbf{7.08} & \textbf{9.90} & \textbf{13.21} \\
        \bottomrule
    \end{tabular}
\end{table}

\begin{table}[!ht]
    \captionsetup{justification=raggedright,singlelinecheck=false}
    \centering
    \caption{Short-code $-\ln(\mathrm{BER})$ comparison with GNN and Transformer-based decoders.}
    \label{tab:appendix_transformer}
    \scriptsize
    \setlength{\tabcolsep}{1.5pt}
    \begin{tabular}{@{}lc*{5}{@{}p{16pt}@{}r@{\hspace{2pt}}r@{\hspace{2pt}}r}@{}}
        \toprule
        \multirow{2}{*}{Family}
        & \multirow{2}{*}{Code}
        & & \multicolumn{3}{@{}c@{}}{ECCT}
        & & \multicolumn{3}{@{}c@{}}{CrossMPT}
        & & \multicolumn{3}{@{}c@{}}{EfficientMPT}
        & & \multicolumn{3}{@{}c@{}}{GNN}
        & & \multicolumn{3}{@{}c@{}}{E-NBP} \\
        \cmidrule(lr){4-6}
        \cmidrule(lr){8-10}
        \cmidrule(lr){12-14}
        \cmidrule(lr){16-18}
        \cmidrule(lr){20-22}
        & & & 4 dB & 5 dB & 6 dB
          & & 4 dB & 5 dB & 6 dB
          & & 4 dB & 5 dB & 6 dB
          & & 4 dB & 5 dB & 6 dB
          & & 4 dB & 5 dB & 6 dB \\
        \midrule
        BCH & $(31,16)$ & & 6.39 & 8.29 & 10.66 & & 6.98 & 9.25 & \underline{12.48} & & \underline{7.00} & \underline{9.38} & \textbf{12.54} & & 4.89 & 6.46 & 8.40 & & \textbf{7.04} & \textbf{9.52} & 12.44 \\
        BCH & $(63,36)$ & & 4.86 & 6.65 & 9.10 & & \underline{5.03} & \underline{6.91} & \underline{9.37} & & 4.90 & 6.64 & 9.23 & & 3.98 & 5.34 & 7.24 & & \textbf{5.48} & \textbf{7.28} & \textbf{9.69} \\
        BCH & $(63,45)$ & & 5.60 & 7.79 & 10.93 & & \underline{5.90} & \underline{8.20} & \underline{11.62} & & 5.73 & 8.05 & 11.11 & & 4.51 & 6.04 & 8.15 & & \textbf{6.60} & \textbf{9.32} & \textbf{12.90} \\
        BCH & $(63,51)$ & & 5.66 & 7.89 & 11.01 & & \underline{5.78} & \underline{8.08} & \underline{11.41} & & 5.69 & 7.95 & 11.11 & & 4.72 & 6.23 & 8.28 & & \textbf{6.02} & \textbf{8.23} & \textbf{11.55} \\
        \midrule
        Polar & $(64,32)$ & & 6.99 & 9.44 & 12.32 & & \underline{7.50} & 9.97 & \underline{13.31} & & 7.44 & \underline{10.10} & \textbf{13.37} & & 4.62 & 5.82 & 7.10 & & \textbf{7.65} & \textbf{10.16} & 13.25 \\
        Polar & $(64,48)$ & & 6.36 & 8.46 & \underline{11.09} & & \textbf{6.51} & \textbf{8.70} & \textbf{11.31} & & 6.36 & \underline{8.58} & 11.02 & & 4.92 & 6.33 & 8.03 & & \underline{6.49} & 8.48 & \underline{11.09} \\
        Polar & $(128,86)$ & & 6.31 & 9.01 & 12.45 & & \underline{7.51} & \textbf{10.83} & \textbf{15.24} & & 6.44 & \underline{9.32} & 13.07 & & 4.57 & 5.96 & 7.47 & & \textbf{7.60} & \textbf{10.83} & \underline{14.57} \\
        Polar & $(128,96)$ & & 6.31 & 9.12 & 12.47 & & \textbf{7.15} & \textbf{10.15} & \textbf{13.13} & & 6.20 & 9.11 & 12.57 & & 4.61 & 6.00 & 7.46 & & \underline{7.06} & \underline{9.87} & \underline{12.63} \\
        \midrule
        LDPC & $(49,24)$ & & 6.13 & 8.71 & 12.10 & & 6.68 & 9.52 & 13.19 & & \underline{6.78} & \underline{9.70} & \underline{13.68} & & 5.86 & 8.05 & 11.06 & & \textbf{7.73} & \textbf{10.83} & \textbf{14.47} \\
        LDPC & $(121,60)$ & & 5.17 & 8.31 & 13.30 & & \underline{5.74} & \underline{9.26} & \underline{14.78} & & 5.62 & 9.04 & 14.73 & & 5.17 & 8.12 & 12.09 & & \textbf{6.98} & \textbf{10.97} & \textbf{16.62} \\
        LDPC & $(121,70)$ & & 6.40 & 10.21 & 16.11 & & \underline{7.06} & \underline{11.39} & \underline{17.52} & & 6.96 & 11.31 & 16.97 & & 6.32 & 9.63 & 13.56 & & \textbf{8.44} & \textbf{13.19} & \textbf{19.18} \\
        LDPC & $(121,80)$ & & 7.41 & 11.51 & 16.44 & & \underline{7.99} & \underline{12.75} & \underline{18.15} & & 7.95 & 12.40 & 17.90 & & 7.04 & 10.54 & 14.72 & & \textbf{9.44} & \textbf{14.47} & \textbf{20.77} \\
        \midrule
        MacKay & $(96,48)$ & & 7.38 & 10.72 & 14.83 & & \underline{7.97} & \underline{11.77} & \underline{15.52} & & 7.85 & 11.31 & 15.47 & & 7.08 & 9.78 & 12.66 & & \textbf{9.71} & \textbf{13.23} & \textbf{16.12} \\
        CCSDS & $(128,64)$ & & 6.88 & 10.90 & 15.90 & & \underline{7.68} & 11.88 & \underline{17.50} & & 7.59 & \underline{11.94} & 17.36 & & 6.55 & 9.76 & 13.14 & & \textbf{10.06} & \textbf{15.18} & \textbf{21.46} \\
        Turbo & $(132,40)$ & & 4.74 & 6.54 & 9.06 & & \underline{5.55} & \underline{7.92} & \underline{10.94} & & 4.36 & 6.04 & 8.46 & & 2.25 & 2.53 & 2.85 & & \textbf{7.08} & \textbf{9.90} & \textbf{13.21} \\
        \bottomrule
    \end{tabular}
\end{table}

\paragraph{Reference results and official implementations.}
Tables~\ref{tab:appendix_bp_derived} and \ref{tab:appendix_transformer} report the complete short-code results across all evaluated codes. The E-NBP and Transformer configurations follow the main short-code comparison in Section~\ref{sec:experimental_setup}. In each table, the best and second-best results for each code and SNR are shown in bold and underlined, respectively. Higher values are better; ties at the displayed precision receive the same formatting.

BER values of BP, Hyp-BP, AR-BP, ECCT, CrossMPT, and EfficientMPT are taken from \citet{park2025crossmpt, park2026efficientmpt}. Baseline results not reported in these sources are obtained by evaluating the respective official implementations, including those of \href{https://github.com/iil-postech/efficientmpt}{EfficientMPT} and \href{https://github.com/NVlabs/gnn-decoder}{GNN}~\citep{cammerer2022gnn}. GNN models follow the authors' released training configurations where available and the closest available configuration otherwise, using unrolling depths of eight for BCH codes and ten for the remaining codes. For the results reported here, all GNN models use six decoding iterations at inference. 

E-NBP yields lower BER than CrossMPT on multiple BCH and LDPC codes, as well as the evaluated CCSDS and Turbo codes. These results demonstrate substantial improvements over BP and competitive performance against strong Transformer-based decoders.

\section{Zero-Shot Robustness to Rayleigh Fading}
\label{app:rayleigh}

To assess zero-shot robustness, we evaluate AWGN-trained E-NBP checkpoints directly under Rayleigh fading without channel-specific adaptation.
E-NBP uses six decoding iterations and message dimension $d=128$, matching the layer count and embedding dimension of CrossMPT.
Each symbol follows $y_v=h_v(1-2x_v)+z_v$, where $h_v\overset{\mathrm{i.i.d.}}{\sim}\mathrm{Rayleigh}(s=1.0)$ is the fading coefficient and $z_v\sim\mathcal N(0,\sigma^2)$. The decoder receives the channel LLR obtained from the conditional Gaussian likelihood \citep{valenti2001umts},
\begin{equation}
m_v^{\mathrm{ch}}= \log\frac{p(y_v\mid x_v=0,h_v)}{p(y_v\mid x_v=1,h_v)} =\frac{2h_v}{\sigma^2}y_v.
\label{eq:rayleigh_llr}
\end{equation}
Evaluation uses random codewords and the stopping rule in Section~\ref{sec:experimental_setup}. 

\begin{table}[!ht]
\captionsetup{justification=raggedright,singlelinecheck=false}
\centering
\caption{Zero-shot Rayleigh-fading performance measured by $-\ln(\mathrm{BER})$. Larger values indicate lower BER. The best and second-best results are shown in bold and underlined, respectively.}
\label{tab:appendix_rayleigh}
\scriptsize
\setlength{\tabcolsep}{1.5pt}
\begin{tabular}{@{}lc*{3}{@{}p{16pt}@{}r@{\hspace{2pt}}r@{\hspace{2pt}}r}@{}}
\toprule
\multirow{2}{*}{Family}
& \multirow{2}{*}{Code}
& & \multicolumn{3}{@{}c@{}}{ECCT}
& & \multicolumn{3}{@{}c@{}}{CrossMPT}
& & \multicolumn{3}{@{}c@{}}{E-NBP} \\
\cmidrule(lr){4-6}
\cmidrule(lr){8-10}
\cmidrule(lr){12-14}
& & & 4 dB & 5 dB & 6 dB
& & 4 dB & 5 dB & 6 dB
& & 4 dB & 5 dB & 6 dB \\
\midrule
BCH & $(31,16)$ & & 5.18 & 6.04 & 6.92 & & \underline{5.53} & \underline{6.55} & \underline{7.61} & & \textbf{6.13} & \textbf{7.28} & \textbf{8.46} \\
\midrule
Polar & $(64,32)$ & & 5.53 & 6.62 & 7.80 & & \underline{5.91} & \underline{7.17} & \underline{8.48} & & \textbf{6.60} & \textbf{7.77} & \textbf{9.08} \\
Polar & $(128,64)$ & & 4.31 & 5.37 & 6.63 & & \underline{4.70} & \underline{5.93} & \underline{7.34} & & \textbf{5.58} & \textbf{7.02} & \textbf{8.60} \\
Polar & $(128,86)$ & & 4.02 & 4.81 & 5.70 & & \underline{4.41} & \underline{5.38} & \underline{6.46} & & \textbf{4.59} & \textbf{5.67} & \textbf{6.89} \\
\midrule
LDPC & $(121,70)$ & & 3.91 & 4.97 & 6.31 & & \underline{4.25} & \underline{5.53} & \underline{7.11} & & \textbf{5.63} & \textbf{7.50} & \textbf{9.74} \\
\midrule
CCSDS & $(128,64)$ & & 2.46 & 3.97 & 5.79 & & \underline{5.25} & \underline{6.94} & \underline{8.92} & & \textbf{7.27} & \textbf{9.66} & \textbf{12.25} \\
\bottomrule
\end{tabular}
\end{table}

Table~\ref{tab:appendix_rayleigh} shows successful zero-shot transfer across BCH, polar, LDPC, and CCSDS codes without adapting the learned parameters to Rayleigh fading. E-NBP achieves lower BER than ECCT and CrossMPT across all evaluated codes and SNRs under Rayleigh fading without retraining. These results suggest that explicitly retaining BP message-passing operations may reduce reliance on training-channel statistics and improve robustness to channel mismatch relative to the evaluated Transformer-based decoders.

\newpage

\section{Additional Complexity Analysis}
\label{app:complexity_parameters}

\paragraph{Inference FLOPs.}
For all models, each multiply--accumulate, scalar arithmetic
operation, and function evaluation is counted as one operation.
Total counts include the remaining computations required
for inference, while
Table~\ref{tab:flops_operation_components} summarizes
the principal costs.

In E-NBP, each V2C update requires $2Ed^2$ operations
for the $\BE$ and $\BS$ transformations, $4Ed$ for
extrinsic aggregation and message combination, and
$3Ed+E$ for SR, totaling $2Ed^2+7Ed+E$.
Each C2V update requires $7Ed$ operations:
$2Ed$ for two evaluations of Gallager's
function~\citep{gallager1962ldpc}, $2Ed$ for extrinsic
aggregation, $2Ed$ for XOR-based sign processing,
and $Ed$ for learned weighting.

\begin{table}[!htbp]
\centering
\captionsetup{skip=2pt}
\caption{Principal FLOPs per forward pass ($N$: Transformer layers; $\bar{\ell}$: E-NBP iterations).}
\label{tab:flops_operation_components}
\footnotesize
\setlength{\tabcolsep}{3pt}
\renewcommand{\arraystretch}{1.18}
\resizebox{\textwidth}{!}{%
\begin{tabular}{@{}ccccc@{}}
\toprule
Operation & ECCT & CrossMPT & EfficientMPT & E-NBP \\
\midrule
Embedding
& $(2n-k)d$
& $(2n-k)d$
& $(2n-k)d$
& $nd$ \\
\midrule
V2C update
& \multirow{2}{*}{$N\!\left[4(2n-k)d^2+2(2n-k)^2d\right]$}
& $N\!\left[2(2n-k)d^2+2n(n-k)d\right]$
& $N\!\left[(3n-k)d^2+Ed\right]$
& $\bar{\ell}\!\left[2Ed^2+7Ed+E\right]$ \\
\cmidrule(lr){1-1}\cmidrule(lr){3-5}
C2V update
&
& $N\!\left[2(2n-k)d^2+2n(n-k)d\right]$
& $N\!\left[(3n-2k)d^2+Ed\right]$
& $7\bar{\ell}Ed$ \\
\midrule
FFN
& $8N(2n-k)d^2$
& $8N(2n-k)d^2$
& $8N(2n-k)d^2$
& -- \\
\midrule
Readout
& $(2n-k)d+n(2n-k)$
& $(2n-k)d+n(2n-k)$
& $Ed+2nd$
& $2nd$ \\
\bottomrule
\end{tabular}%
}
\end{table}

For Transformer-based decoders, the principal costs arise
from embedding, attention updates, FFNs, and readout.
For CrossMPT and EfficientMPT, V2C and C2V denote
magnitude-to-syndrome and syndrome-to-magnitude updates,
respectively.
EfficientMPT aggregates information through the
PCM~\citep{park2026efficientmpt}; we count each aggregation
as $Ed$ operations using its $E$ nonzero entries.
Readout is counted only at the final iteration/layer
for all models.

E-NBP limits its $d^2$-dependent computation to two
V2C transformations, while EfficientMPT performs both
attention projections and FFNs.
These operations cost $2Ed^2$ per iteration for E-NBP
and $11(2n-k)d^2$ per layer for EfficientMPT.
Thus, for sufficiently sparse Tanner graphs satisfying
$2E<11(2n-k)$, E-NBP has a lower cost for these operations
at the same dimension and iteration/layer count.

\begingroup
\newcommand{\enbpcell}[1]{\cellcolor{black!8}#1}
\begin{table}[h]
\centering
\captionsetup{skip=3pt}
\caption{FLOPs across codes. Short codes: E-NBP $(12,64)$ and MPT $(6,128)$; long codes: all models $(10,128)$. Parentheses are normalized to ECCT; lower is better.}
\label{tab:complexity_comparison}
\scriptsize
\setlength{\tabcolsep}{1pt}
\renewcommand{\arraystretch}{1.0}
\newcommand{\flopstack}[1]{\begin{tabular}[c]{@{}c@{}}#1\end{tabular}}
\begin{tabular*}{\textwidth}{@{\extracolsep{\fill}}>{\centering\arraybackslash}m{\dimexpr.085\textwidth-2\tabcolsep\relax}>{\centering\arraybackslash}m{\dimexpr.076\textwidth-2\tabcolsep\relax}>{\centering\arraybackslash}m{\dimexpr.125\textwidth-2\tabcolsep\relax}>{\centering\arraybackslash}m{\dimexpr.10\textwidth-2\tabcolsep\relax}>{\centering\arraybackslash}m{\dimexpr.0775\textwidth-2\tabcolsep\relax}@{\hspace{.013\textwidth}}>{\centering\arraybackslash}m{\dimexpr.145\textwidth-2\tabcolsep\relax}>{\centering\arraybackslash}m{\dimexpr.076\textwidth-2\tabcolsep\relax}>{\centering\arraybackslash}m{\dimexpr.125\textwidth-2\tabcolsep\relax}>{\centering\arraybackslash}m{\dimexpr.10\textwidth-2\tabcolsep\relax}>{\centering\arraybackslash}m{\dimexpr.0775\textwidth-2\tabcolsep\relax}@{}}
\toprule
\multicolumn{5}{c}{Short codes} & \multicolumn{5}{c}{Long codes} \\
\cmidrule(lr){1-5}\cmidrule(lr){6-10}
Code & \mbox{E-NBP} & EfficientMPT & CrossMPT & ECCT & Code & \mbox{E-NBP} & EfficientMPT & CrossMPT & ECCT \\
\cmidrule(lr){1-5}\cmidrule(lr){6-10}
\flopstack{BCH\\$(31,16)$}
& \enbpcell{\flopstack{15.3 M\\(26\%)}}
& \flopstack{50.9 M\\(86\%)}
& \flopstack{56.8 M\\(96\%)}
& \flopstack{58.9 M\\(100\%)}
& \flopstack{WiMAX LDPC\\$(576,432)$}
& \enbpcell{\flopstack{0.73 G\\(24\%)}}
& \flopstack{1.33 G\\(44\%)}
& \flopstack{1.94 G\\(64\%)}
& \flopstack{3.01 G\\(100\%)} \\

\flopstack{BCH\\$(63,45)$}
& \enbpcell{\flopstack{40.1 M\\(37\%)}}
& \flopstack{89.8 M\\(82\%)}
& \flopstack{101.1 M\\(93\%)}
& \flopstack{108.9 M\\(100\%)}
& \flopstack{802.11n LDPC\\$(648,540)$}
& \enbpcell{\flopstack{0.82 G\\(25\%)}}
& \flopstack{1.39 G\\(43\%)}
& \flopstack{1.93 G\\(60\%)}
& \flopstack{3.25 G\\(100\%)} \\

\flopstack{Polar\\$(64,32)$}
& \enbpcell{\flopstack{37.5 M\\(28\%)}}
& \flopstack{106.2 M\\(81\%)}
& \flopstack{122.4 M\\(93\%)}
& \flopstack{131.7 M\\(100\%)}
& \flopstack{WiMAX LDPC\\$(1056,880)$}
& \enbpcell{\flopstack{1.22 G\\(17\%)}}
& \flopstack{2.27 G\\(32\%)}
& \flopstack{3.59 G\\(51\%)}
& \flopstack{7.07 G\\(100\%)} \\

\flopstack{Polar\\$(128,86)$}
& \enbpcell{\flopstack{103.9 M\\(41\%)}}
& \flopstack{188.7 M\\(74\%)}
& \flopstack{223.1 M\\(87\%)}
& \flopstack{256.2 M\\(100\%)}
& \flopstack{WiMAX LDPC\\$(2304,1152)$}
& \enbpcell{\flopstack{2.52 G\\(6\%)}}
& \flopstack{6.35 G\\(15\%)}
& \flopstack{23.04 G\\(53\%)}
& \flopstack{43.21 G\\(100\%)} \\

\flopstack{LDPC\\$(121,70)$}
& \enbpcell{\flopstack{66.0 M\\(25\%)}}
& \flopstack{194.7 M\\(73\%)}
& \flopstack{235.0 M\\(88\%)}
& \flopstack{267.2 M\\(100\%)}
& \flopstack{5G NR LDPC\\$(3328,640)$}
& \enbpcell{\flopstack{4.36 G\\(4\%)}}
& \flopstack{11.06 G\\(9\%)}
& \flopstack{66.40 G\\(54\%)}
& \flopstack{122.04 G\\(100\%)} \\
\bottomrule
\end{tabular*}
\end{table}
\endgroup

Table~\ref{tab:complexity_comparison} additionally includes codes beyond the BER benchmarks to examine computational scaling; these FLOP counts are calculated analytically without model training.

\begingroup
\setlength{\intextsep}{6pt}
\begin{figure}[h]
\centering
\begin{subfigure}[b]{0.49\textwidth}
    \centering
    \includegraphics[width=\linewidth]{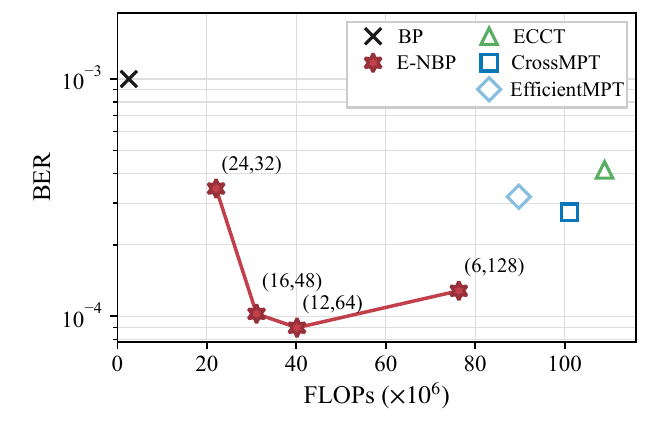}
    \par\vspace{1pt}\makebox[\linewidth][c]{\hspace*{0.155000\linewidth}\footnotesize\textbf{(a)}}
    \end{subfigure}\hfill
\begin{subfigure}[b]{0.49\textwidth}
    \centering
    \includegraphics[width=\linewidth]{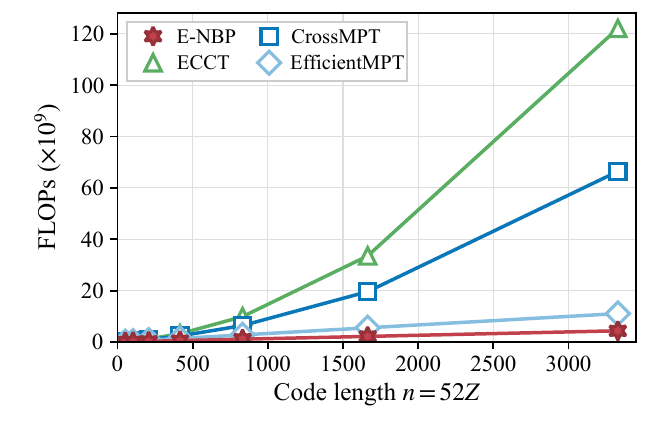}
    \par\vspace{1pt}\makebox[\linewidth][c]{\hspace*{0.155000\linewidth}\footnotesize\textbf{(b)}}
    \end{subfigure}
\par\vspace{0.10em}

\par\vspace{-0.25em}
\caption{(a) BER--FLOPs trade-off for BCH$(63,45)$ at 5 dB. E-NBP labels indicate $(\bar\ell,d)$; the MPT baselines use $(6,128)$ and BP uses 800 decoding iterations. (b) FLOPs for the 5G NR LDPC family, with all models using $(10,128)$.}
\label{fig:appendix_complexity_views}
\end{figure}
\endgroup

Figure~\ref{fig:appendix_complexity_views}(a) compares the BER--FLOPs trade-offs of E-NBP configurations on BCH$(63,45)$ at 5 dB. The $(12,64)$ configuration achieves lower BER and fewer FLOPs than $(6,128)$. Panel (b) shows the FLOP scaling of the 5G NR LDPC family with all models using $(10,128)$; at $Z=64$, E-NBP requires 60.6\% fewer operations than EfficientMPT. Table~\ref{tab:complexity_comparison} reports code-wise FLOPs, with E-NBP shaded.

\section{Dependence on Parity-Check Representation}
\label{app:graph_representation}

\begin{figure}[h]
\centering
\begin{minipage}[t]{0.38\textwidth}
\vspace{0pt}
\centering
\includegraphics[width=\linewidth]{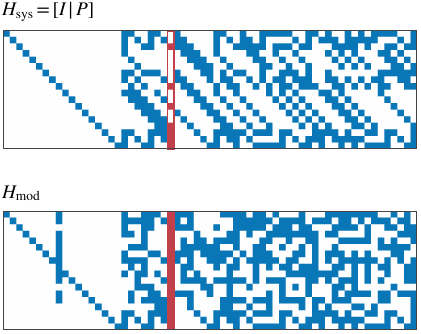}
\end{minipage}%
\hfill
\begin{minipage}[t]{0.60\textwidth}
\vspace{0pt}
\centering
\begingroup
\fontsize{7.4}{8.4}\selectfont
\setlength{\tabcolsep}{2.4pt}
\renewcommand{\arraystretch}{1.04}
\begin{tabular*}{\linewidth}{@{\extracolsep{\fill}}lrr@{}}
\toprule
Statistic & $H_{\mathrm{sys}}$ & $H_{\mathrm{mod}}$ \\
\midrule
Maximum VN degree & 11 & 18 \\
Maximum CN degree & 28 & 32 \\
Number of edges & 368 & 456 \\
Number of 4-cycles & 5,349 & 13,570 \\
\bottomrule
\end{tabular*}

\vspace{0.55em}

\fontsize{6.1}{7.0}\selectfont
\setlength{\tabcolsep}{1.0pt}
\begin{tabular*}{\linewidth}{@{\extracolsep{\fill}}lrrrrrrrrr@{}}
\toprule
& \multicolumn{3}{c}{4 dB} & \multicolumn{3}{c}{5 dB} & \multicolumn{3}{c}{6 dB} \\
\cmidrule(lr){2-4}\cmidrule(lr){5-7}\cmidrule(l){8-10}
Decoder
& $H_{\mathrm{sys}}$ & $H_{\mathrm{mod}}$ & $\Delta\%$
& $H_{\mathrm{sys}}$ & $H_{\mathrm{mod}}$ & $\Delta\%$
& $H_{\mathrm{sys}}$ & $H_{\mathrm{mod}}$ & $\Delta\%$ \\
\midrule
BP-6 & $4.56$ & $4.16$ & $49.8$ & $5.68$ & $5.04$ & $89.2$ & $7.05$ & $6.04$ & $174.6$ \\
BP-50 & $4.77$ & $4.21$ & $75.6$ & $6.25$ & $5.10$ & $215.7$ & $8.32$ & $6.28$ & $665.1$ \\
ECCT & $5.60$ & $5.67$ & $-7.1$ & $7.79$ & $7.86$ & $-7.1$ & $10.93$ & $11.02$ & $-8.8$ \\
CrossMPT & $5.90$ & $5.89$ & $1.1$ & $8.20$ & $8.24$ & $-3.8$ & $11.62$ & $11.49$ & $13.5$ \\
\rowcolor{red!5} E-NBP & $6.38$ & $5.96$ & $52.1$ & $8.97$ & $8.30$ & $94.8$ & $12.35$ & $11.26$ & $197.4$ \\
\bottomrule
\end{tabular*}
\endgroup
\end{minipage}%
\caption{Comparison of systematic and modified parity-check representations for BCH$(63,45)$. The highlighted column is the target of the row-equivalent modification. Performance entries are $-\ln(\mathrm{BER})$; $\Delta\%$ is the relative BER change from $H_{\mathrm{sys}}$ to $H_{\mathrm{mod}}$.}
\label{fig:graph_representation}
\end{figure}

We compare the systematic PCM $H_{\mathrm{sys}}=[I\mid P]$ of BCH$(63,45)$ with a row-equivalent $H_{\mathrm{mod}}$ constructed to intentionally increase a target VN degree. Both PCMs have rank 18 and define the same code, but the transformation increases the edge count from 368 to 456 and the number of 4-cycles from 5,349 to 13,570. Figure~\ref{fig:graph_representation} reports the graph statistics, $-\ln(\mathrm{BER})$, and the percentage BER change $\Delta\%$ from $H_{\mathrm{sys}}$ to $H_{\mathrm{mod}}$; positive values indicate degradation. For this experiment, E-NBP uses $(\bar\ell,d)=(6,128)$, and BP is evaluated with 6 and 50 iterations.

At 6~dB, the modified PCM substantially degrades BP and E-NBP, whereas the Transformer changes remain within 13.5\%. The modified representation therefore causes larger degradation for the evaluated BP-family decoders. Since BP-based decoders exchange messages along Tanner-graph edges, their decoding performance strongly depends on the graph structure. This highlights parity-check representation selection as an important design factor for E-NBP; optimizing it is left for future work.

\newpage

\section{Resolving Persistent Errors and intra-dimensional Readout Behavior}
\label{app:readout_analysis}
\label{sec:readout_analysis}

Figure~\ref{fig:readout_analysis}(a) and (b) show the bit-wise decision LLRs during decoding of a received word that NBP fails to decode but E-NBP decodes successfully. The example uses BCH$(31,16)$ at 5~dB and displays bits 16--31. NBP uses $\bar\ell=100$, whereas E-NBP uses $\bar\ell=5$ and $d=20$, giving both configurations $\bar\ell d=100$. An all-zero codeword is transmitted, so a positive decision LLR indicates a correct decision for the corresponding bit.

\begingroup
\setlength{\intextsep}{8pt}
\begin{figure}[!htbp]
    \centering
    \captionsetup[subfigure]{justification=centering,singlelinecheck=true,skip=3pt}
    \hbox to \textwidth{%
        \hfil
        \parbox[b]{0.50\textwidth}{%
            \centering
            \hbox to \linewidth{%
                \parbox[b]{0.84\linewidth}{%
                    \captionsetup[subfigure]{margin={0.12\linewidth,0pt}}%
                    \captionsetup[subfigure]{margin={0.119922\linewidth,0pt}}%
                    \subcaptionbox{NBP}[\linewidth]{%
                        \includegraphics[width=\linewidth]{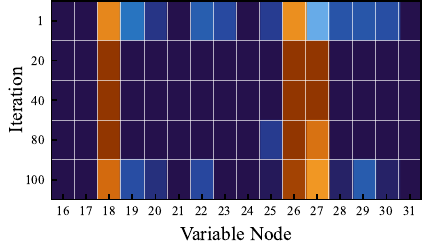}%
                    }%
                    \par\vspace{0.30em}
                    \captionsetup[subfigure]{margin={0.121390\linewidth,0pt}}%
                    \subcaptionbox{E-NBP}[\linewidth]{%
                        \hspace*{0.03\linewidth}%
                        \includegraphics[width=0.97\linewidth]{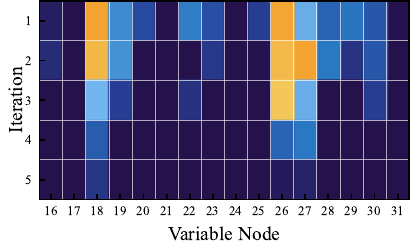}%
                    }%
                }%
                \hspace{0.01\linewidth}%
                \parbox[b]{0.14\linewidth}{%
                    \centering
                    \raisebox{1.3\baselineskip}{%
                        \includegraphics[height=7.1\linewidth]{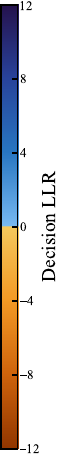}%
                    }%
                }%
            }%
        }%
        \hspace{0.02\textwidth}%
        \parbox[b]{0.46\textwidth}{%
            \centering
            \captionsetup[subfigure]{margin={0.190922\linewidth,0pt}}%
                    \subcaptionbox{Dimension contribution}[\linewidth]{%
                \includegraphics[width=\linewidth]{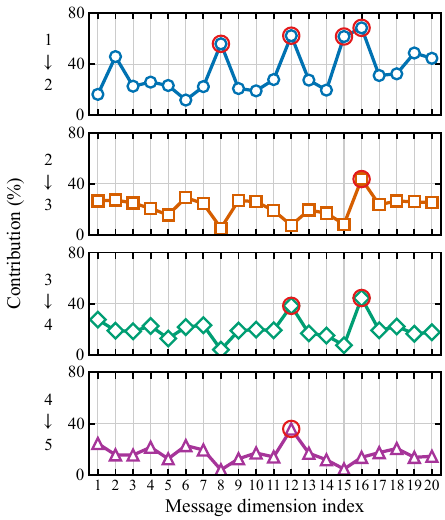}%
            }%
        }%
        \hfil
    }
    \caption{BCH$(31,16)$ at 5~dB: decision-LLR trajectories for (a) NBP and (b) E-NBP, and (c) iteration-wise dimension contributions.}
    \label{fig:readout_analysis}
\end{figure}
\endgroup

For this failure frame, some bits remain incorrect throughout NBP decoding, exhibiting persistent errors consistent with trapping-set behavior. E-NBP resolves these trapped errors within a few decoding iterations and decodes the entire codeword correctly by iteration 4.

Beyond this individual example, panel (c) aggregates corrected-bit
events across frames to identify the message dimensions that
contribute most frequently to error correction at each iteration transition. Decomposing the readout aggregation in Eq.~\eqref{eq:enbp_readout}, the contribution of dimension $i$ to the decision LLR of bit $v$ at iteration $\ell$ is
\begin{equation}
    m_{v,i}^{(\ell)} = r_i^{(\ell)}\left(m_{v,i}^{\mathrm{ch}} + \sum_{c\in\mathcal N(v)}m_{c\to v,i}^{(\ell)}\right).
    \label{eq:dimension_readout_contribution}
\end{equation}
These contributions sum to the decision LLR, $m_v^{(\ell)}=\sum_{i=1}^{d}m_{v,i}^{(\ell)}$.

For each iteration transition, we define the escape contribution of dimension $i$ as the percentage of corrected-bit events for which its readout contribution $m_{v,i}^{(\ell)}$ changes from strictly negative to strictly positive, after sign alignment by $(-1)^{x_v}$. A corrected-bit event denotes an incorrect bit decision that becomes correct at that transition. Multiple dimensions can contribute to the same correction, so their frequencies need not sum to 100\%.

The dominant contribution pattern changes across decoding iterations. Dimensions 8, 12, 15, and 16 are prominent at the $1\!\to\!2$ transition. Dimension 16 contributes most frequently at the $2\!\to\!3$ and $3\!\to\!4$ transitions, whereas dimension 12 contributes most frequently at $4\!\to\!5$. These changing patterns indicate that different message dimensions play distinct roles in correcting errors across decoding iterations. This suggests that expanding the message dimension in E-NBP provides a direction for performance improvement distinct from increasing the number of iterations in conventional BP decoding.

\clearpage
\hypersetup{hidelinks}
\section{STRUCTURAL PROPERTIES OF E-NBP}
\label{app:dimension_expansion}

\begingroup
\setlength{\parskip}{0pt}
\setlength{\abovedisplayskip}{4pt}
\setlength{\belowdisplayskip}{4pt}
\setlength{\abovedisplayshortskip}{3pt}
\setlength{\belowdisplayshortskip}{3pt}

We characterize E-NBP through nesting, codeword symmetry, and scalar-branch decomposition. For the decoder-family statements below, NBP denotes the scalar neural BP family obtained from Eqs.~\eqref{eq:enbp_v2c}--\eqref{eq:enbp_readout} with $d=1$ and the same parameter-sharing constraints. This family includes the scalar baseline in Eqs.~\eqref{eq:scalar_v2c}--\eqref{eq:decision_llr} and accommodates scalar self-feedback and successive relaxation.

\begin{enbpproposition}[Scalar recovery and message-dimension expansion]
\label{lem:enbp_nesting}
At a fixed Tanner graph and decoding depth, E-NBP reduces to the specified scalar neural BP family when $d=1$ and preserves every dimension-$d$ decoder when expanded to dimension $d+1$. In terms of scalar-output function families,
\begin{equation}
\begin{gathered}
\mathrm{BP}\subseteq\mathrm{NBP}=\mathrm{E\text{-}NBP}(1)
\subseteq\mathrm{E\text{-}NBP}(d)\subseteq\mathrm{E\text{-}NBP}(d+1),\\[3pt]
\left.\mathrm{E\text{-}NBP}(d)\right|_{\text{BP initialization}}
\equiv\mathrm{BP},\qquad d\geq1.
\end{gathered}
\label{eq:enbp_family_and_bp_recovery}
\end{equation}
\end{enbpproposition}
\begin{proof}
For $d=1$, every message and transform is scalar, giving the specified scalar neural BP family. The scalar NBP decoder in Eqs.~\eqref{eq:scalar_v2c}--\eqref{eq:decision_llr} is recovered by $h_v=r^{(\ell)}=\BE^{(\ell)}=g_{v\to c}^{(\ell)}=1$, $\BS^{(\ell)}=0$, with learnable C2V weights. For any $d$, $\BE^{(\ell)}=\mathbf I_d$ and $\BS^{(\ell)}=\mathbf0$ initialize uncoupled NBP-style coordinates. Additionally setting $\mathbf h_v=\mathbf1_d$, $w_{c\to v,i}^{(\ell)}=g_{v\to c}^{(\ell)}=1$, and $\mathbf r^{(\ell)}=\mathbf1_d/d$ makes every coordinate follow the same BP recursion from zero messages, so their mean equals BP at every iteration. The implemented Xavier-normal embedding perturbations break coordinate symmetry around this unperturbed BP reference. To embed any dimension-$d$ model in dimension $d+1$, append zero to $\mathbf h_v$ and $\mathbf r^{(\ell)}$, append one to each C2V-weight vector, and retain the relaxation factors. Preserve the original $d\times d$ blocks of $\BE^{(\ell)}$ and $\BS^{(\ell)}$, set all couplings to the new coordinate to zero, and set its diagonal entries to one and zero, respectively. The retained coordinates have unchanged V2C and dimension-wise C2V updates. Induction over iterations preserves their messages, and the zero appended readout weight preserves the scalar output.
\end{proof}
Figure~\ref{fig:bch_budget_and_residual}(a) examines this message-dimension design axis empirically alongside scalar BP/NBP depth sweeps.

We next establish codeword symmetry for the full E-NBP architecture, including cross-dimensional mixing and self-feedback. The proof applies directly to its vector-message updates for arbitrary fixed learned parameters.

\begin{enbpproposition}[Codeword symmetry and all-zero codeword training]
\label{prop:enbp_symmetry}
For a binary linear code over a binary-input output-symmetric memoryless channel, E-NBP preserves codeword symmetry for every fixed choice of its learned parameters. For any codeword $\mathbf x$, let $s_v=(-1)^{x_v}$. At every decoding iteration, the output satisfies $m_v^{(\ell)}(\mathbf s\odot\boldsymbol\lambda)=s_vm_v^{(\ell)}(\boldsymbol\lambda)$. Consequently, its expected multi-iteration BCE is independent of the transmitted codeword, permitting all-zero codeword training.
\end{enbpproposition}
\begin{proof}
Multiplying the input LLR at node $v$ by $s_v$ multiplies its entire channel-message vector by $s_v$. Assume that the incoming C2V messages and the previous V2C message at node $v$ obey this sign relation. Let $\mathbf u$ be the extrinsic C2V aggregate and $\mathbf z$ the self-edge C2V message. All coordinates of both vectors acquire the same factor $s_v$, and hence
\[
\BE^{(\ell)}(s_v\mathbf u)+\BS^{(\ell)}(s_v\mathbf z)
=s_v\bigl(\BE^{(\ell)}\mathbf u+\BS^{(\ell)}\mathbf z\bigr).
\]
Thus arbitrary cross-dimensional transforms preserve the sign relation. The dimension-wise successive relaxation also preserves this relation. At a check node, the parity constraint gives $\prod_{v'\in\mathcal N(c)\setminus\{v\}}s_{v'}=s_v$. Since $\tanh$ and $\operatorname{atanh}$ are odd, the dimension-wise SP update has the same sign relation; the learned C2V weights preserve it as well. Starting from zero messages, induction and the linear readout establish this codeword sign-equivariance relation. Channel symmetry makes the sign-aligned LLR distribution for any transmitted codeword identical to that for the all-zero codeword. Each BCE term is $\log(1+\exp[-s_vm_v^{(\ell)}])$, so its expectation, and the average over iterations, is codeword independent.
\end{proof}
The proposition extends the codeword-symmetry property of BP/NBP~\citep{nachmani2018deep} to the cross-dimensional mixing and self-feedback of E-NBP. An unconstrained learned update need not preserve this property: for example, $f(z)=\tanh(az+b)$ generally satisfies $f(-z)\ne-f(z)$ when $b\ne0$. E-NBP preserves the required sign relations throughout embedding, message updates, and readout. This guaranteed codeword symmetry distinguishes E-NBP from general MLP-based GNN decoders, which also use vector messages but do not enforce this property by construction.

\begin{enbpproposition}[Embedding-only E-NBP as an ensemble of parallel NBPs]
\label{prop:enbp_ensemble}
If $\BE^{(\ell)}=\mathbf I_d$ and $\BS^{(\ell)}=\mathbf0$ at every iteration, E-NBP decomposes into $d$ parallel NBPs, followed by a learned linear combination of their decision LLRs. The branches exchange no messages across dimensions.
\end{enbpproposition}
\begin{proof}
Under these conditions, the $i$th coordinate of Eq.~\eqref{eq:enbp_v2c} follows the scalar extrinsic V2C update using the $i$th component of the embedded channel LLR. The subsequent updates in Eqs.~\eqref{eq:enbp_sr}--\eqref{eq:enbp_c2v} also act independently within each dimension. Starting from zero messages, each dimension therefore follows a separate scalar NBP recursion. The readout in Eq.~\eqref{eq:enbp_readout} linearly combines the decision LLRs of these $d$ branches, yielding an ensemble of parallel NBPs.
\end{proof}
Here, parallel refers to the message recursions; the branches can still be jointly trained. Full E-NBP contains this embedding-only ensemble as a special case, while learned off-diagonal transforms enable information exchange between branches during message updates.

Figure~\ref{fig:dimension_matrices} visualizes the effective matrices learned on BCH$(63,45)$ with $(\bar\ell,d)=(6,16)$. Starting from $(\BE,\BS)=(\mathbf I_d,\mathbf0)$, training introduces off-diagonal entries that couple message dimensions. Figure~\ref{fig:dimension_energy} reports their off-diagonal energy fractions, defined in the caption.
From decoding iteration 2 to 6 of one trained decoder, $\rho(\BE)$ rises from $7.3\%$ to $23.2\%$ and $\rho(\BS)$ from $24.6\%$ to $63.8\%$. Together with the heatmaps, these fractions show iteration-dependent coupling patterns and an overall increase in the relative off-diagonal weight energy toward later iterations.

\begingroup
\setlength{\intextsep}{3pt}
\begin{figure}[H]
\captionsetup{font=small,skip=1pt}
\centering
\begin{subfigure}{\linewidth}
\centering\includegraphics[width=0.95\linewidth]{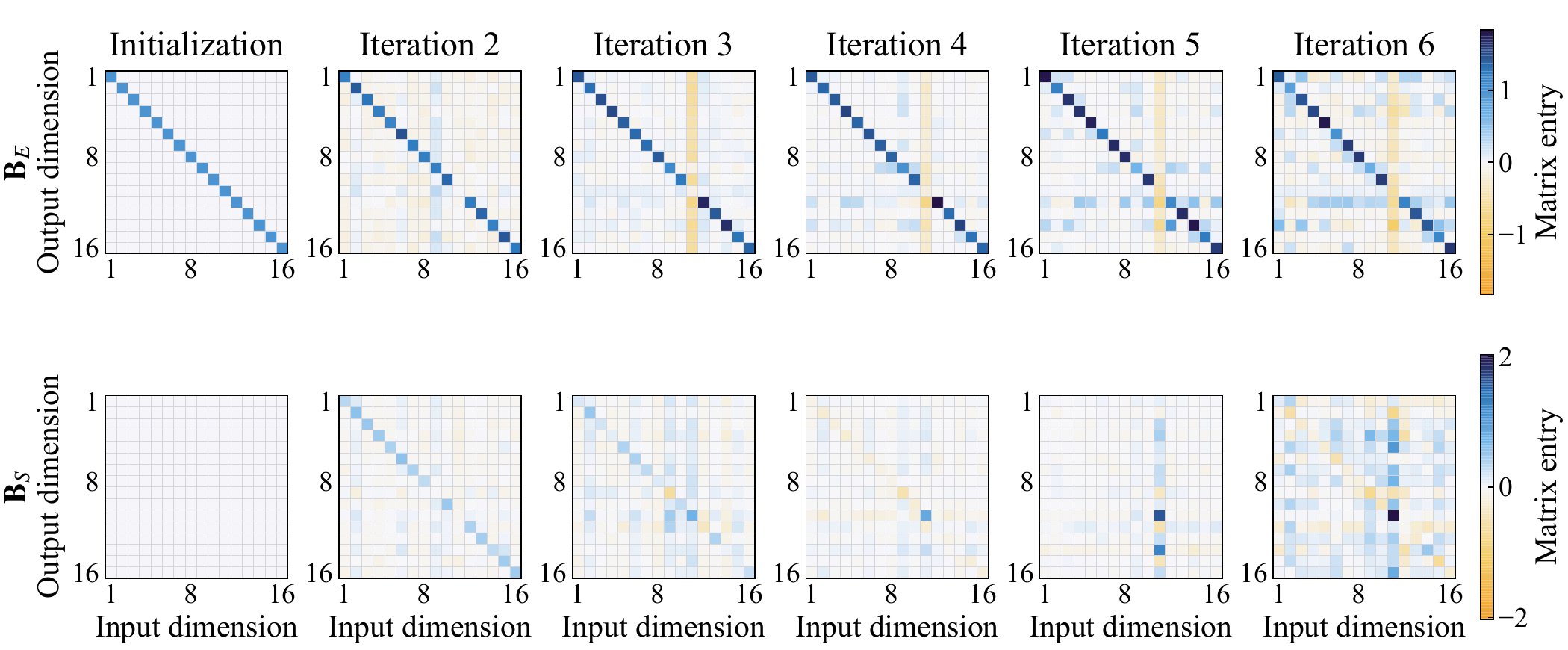}
\caption{Effective extrinsic and self-feedback matrices.}
\label{fig:dimension_matrices}
\end{subfigure}
\par\vspace{0.1em}
\begin{subfigure}{\linewidth}
\centering
\includegraphics[width=0.55\linewidth]{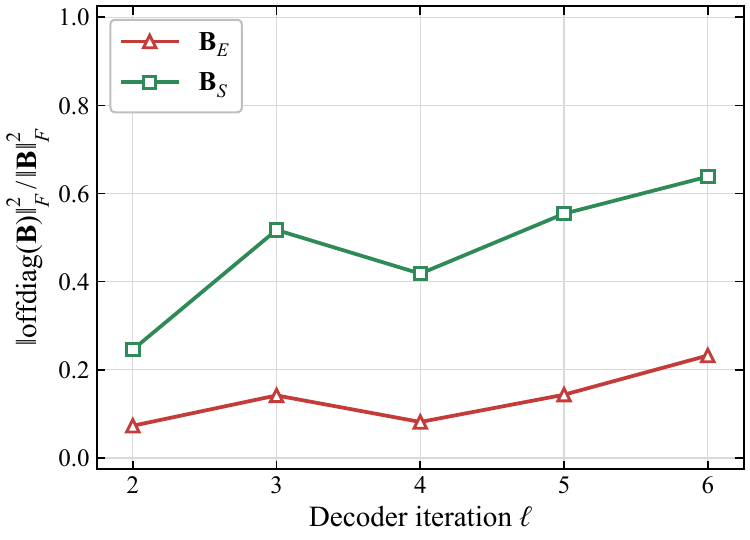}
\caption{Off-diagonal matrix-energy fractions.}
\label{fig:dimension_energy}
\end{subfigure}
\par\vspace{0.1em}
\caption{Learned coupling for BCH$(63,45)$, $(\bar\ell,d)=(6,16)$. (a) Initialization $(\mathbf I_{16},\mathbf0)$ and decoding iterations 2--6; rows/columns index output/input dimensions, with shared color scales per matrix type. (b) Off-diagonal energy fractions $\rho(\mathbf B)=\|\operatorname{offdiag}(\mathbf B)\|_F^2/\|\mathbf B\|_F^2$ for $\mathbf B\ne\mathbf0$, where $\operatorname{offdiag}$ removes the diagonal. Red triangles: $\BE$; green squares: $\BS$.}
\end{figure}
\endgroup

\endgroup

\end{document}